\documentclass[lettersize,journal,twoside]{IEEEtran} %
\IEEEoverridecommandlockouts

\usepackage{cite}
\usepackage{amsmath,amssymb,amsfonts}
\usepackage{algorithm}
\usepackage{algorithmic}
\usepackage{textcomp}
\usepackage{xcolor}
\usepackage{bm}
\usepackage{graphicx}
\usepackage{booktabs}
\usepackage{multirow}
\usepackage{adjustbox} 
\usepackage{url}
\usepackage{caption}
\usepackage{subcaption}

\newtheorem{theorem}{Theorem}

\def\BibTeX{{\rm B\kern-.05em{\sc i\kern-.025em b}\kern-.08em
    T\kern-.1667em\lower.7ex\hbox{E}\kern-.125emX}}

\usepackage{pbalance}

\makeatletter
\newcommand{\linebreakand}{%
  \end{@IEEEauthorhalign}
  \hfill\mbox{}\par
  \mbox{}\hfill\begin{@IEEEauthorhalign}
}
\makeatother

\author{
Frederick Owusu-Ambrose, \IEEEmembership{Graduate Student Member, IEEE}, Parham Kebria, \IEEEmembership{Senior Member, IEEE}, Abdul-Rauf Nuhu, Ahmad Mohammadi, Yonas Ayalew, Benjamin Lartey, and Abdollah Homaifar$^{*}$, \IEEEmembership{Life Member, IEEE}
\thanks{Authors are with the Department of Electrical and Computer Engineering at North Carolina A\&T State University, Greensboro, NC 27411, USA. $^{*}$Corresponding author: homaifar@ncat.edu}

\thanks{This material is based upon work supported by the U.S. Department of Transportation under Grant No. 69A3552348327 for the CARMEN+ University Transportation Center. Supplemental support was provided by NASA-ULI under Cooperative Agreement Numbers 80NSSC20M0161 and 80NSSC25M7098, the National Science Foundation (NSF) under Grant 2301553, and NC-DOT AAM and UAS under Grant RP2025-43.}
}

\begin{document}
\title{Inferring GNSS Spoofing Parameters from Estimator Residual Sequences} 

\maketitle

\begin{abstract}
Estimator residuals are widely used for Global Navigation Satellite Systems spoofing detection and integrity monitoring in autonomous and connected vehicle localization, yet their capacity to support estimation of the parameters governing the underlying spoofing process remains unexplored. This paper formulates parameter recovery as an estimator-induced inverse problem using finite residual trajectories from nonlinear recursive estimators. Recoverability is examined through global trajectory distinguishability and Jacobian-based local identifiability and conditioning. Spoofing parameters are estimated through direct model-based inversion using covariance-weighted nonlinear least squares and supervised learning using conventional regression and temporal neural networks. Experiments on KITTI-derived spoofed trajectories using Unscented Kalman Filter residuals demonstrate recovery of step-bias and ramp-rate parameters. Temporal neural networks generally improve recovery over conventional regression, while incorporating residual statistics and estimator covariance information further improves most learning-based methods. Sensitivity experiments show that increasing measurement uncertainty degrades recovery, while shifts in the observation window relative to spoofing onset affect recovery depending on the spoofing profile and the portion of the residual trajectory retained. These findings establish estimator residuals as informative signals for spoofing-parameter inference beyond conventional anomaly detection.
\end{abstract}

\begin{IEEEkeywords}
GNSS spoofing, autonomous and connected vehicles, vehicle navigation, estimator residuals, nonlinear state estimation, spoofing-parameter estimation.
\end{IEEEkeywords}

\section{Introduction}
\label{sec:intro}

\IEEEPARstart{G}{lobal} Navigation Satellite Systems (GNSS) provide a critical global reference for vehicle navigation, positioning, and timing in modern autonomous and connected transportation systems \cite{Badue2021SelfDriving,Bijjahalli2021HighIntegrityAV,Suo2022LocationCyberCAV,kebria2020autonomous}. Because civil GNSS signals are unauthenticated and received at extremely low power, they remain vulnerable to spoofing attacks in which counterfeit signals induce controlled errors in the navigation solution \cite{Psiaki2016SpoofingSurvey,kebria2018deep}. Unlike jamming, which typically disrupts signal availability, spoofing can preserve apparently plausible navigation measurements while introducing either abrupt or gradually evolving biases. Slowly varying attacks are particularly challenging because their incremental effects can remain compatible with conventional consistency and residual-monitoring mechanisms while progressively degrading the estimated navigation state \cite{Humphreys2008Assessing,Tippenhauer2011Requirements,Gao2022SlowSpoofing}.

Existing GNSS spoofing defenses span several complementary directions. Signal-level methods analyze radio-frequency characteristics such as received-power anomalies, Doppler inconsistencies, and correlation distortions \cite{BorhaniDarian2022Review}. Within navigation estimators, residual- and consistency-based integrity-monitoring methods use discrepancies between predicted and observed measurements to detect, exclude, or flag corrupted navigation information \cite{BarShalom2001Estimation,Anderson1979OptimalFiltering,Liu2023ResidualFDE,Zhou2025DopplerRAIM}. More recent vehicular approaches combine sensor fusion, vehicle-motion consistency, learned trajectory behavior, and external positioning information to detect or mitigate GNSS spoofing \cite{Dasgupta2022SensorFusionGNSS,Yang2023GPSSpoofingLFD,Zhou2024VelocityConsistency,Wang2023InfrastructureGPS,Chen2025SecurePositionGPS}. Although these methods differ substantially in sensing modality and inference mechanism, they primarily use spoofing-induced inconsistencies as evidence for attack detection, integrity assessment, measurement rejection, or navigation-state mitigation.

A fundamentally different question, however, remains largely unexplored: \emph{can the parameters governing the underlying spoofing process be recovered from finite estimator residual trajectories?} In recursive state estimation, residuals arise from the mismatch between predicted and observed measurements \cite{Kalman1960Filtering}.  Under spoofing, the temporal evolution of these residual trajectories is governed jointly by the injected spoofing process and the recursive estimator dynamics, making them estimator-induced responses rather than direct observations of the underlying attack \cite{Liu2018SpoofingImpact}. Consequently, the parameter-to-residual mapping induced by the recursive estimator dynamics naturally defines an estimator-induced inverse problem for spoofing-parameter recovery. Addressing this problem therefore requires understanding not only whether spoofing-process information remains encoded within finite residual trajectories, but also the conditions under which it remains recoverable.

The main contributions of this paper are summarized as follows.

\begin{itemize}

\item We formulate spoofing-parameter recovery as an estimator-induced inverse problem in which recursive estimator dynamics induce a nonlinear mapping from spoofing-process parameters to finite residual trajectories.

\item We develop a finite-window recoverability analysis by deriving complementary global and local characterizations that establish the conditions under which spoofing-process parameters are recoverable from finite residual trajectories.

\item We evaluate the proposed estimator-induced inverse formulation through complementary direct model-based optimization and supervised inverse estimation using residual and residual-derived representations, demonstrating recovery of step-bias and ramp-rate spoofing parameters from finite residual trajectories and the benefits of explicitly modeling their temporal evolution relative to fixed-window statistical representations.

\item We investigate the robustness of spoofing-parameter recovery under temporal misalignment and measurement uncertainty, demonstrating that their effects on inverse-estimation performance are consistent with the proposed recoverability characterization across different estimator families.

\end{itemize}
By establishing spoofing-parameter recovery as an estimator-induced inverse problem, this work extends the role of estimator residuals beyond anomaly detection and integrity monitoring toward principled inverse characterization of spoofing processes.

The remainder of this paper is organized as follows. Section~\ref{sec:related} reviews related work on GNSS spoofing detection and resilient navigation. Section~\ref{sec:formulation} formulates spoofing-parameter recovery as an estimator-induced inverse problem. Section~\ref{sec:method} develops the finite-window recoverability analysis and presents the direct model-based and learning-based inverse-estimation approaches. Section~\ref{sec:experiments} describes the experimental setup and evaluation protocol. Section~\ref{sec:results} presents and discusses the experimental results. Finally, Section~\ref{sec:conclusion} concludes the paper.

\section{Related Work}
\label{sec:related}

Existing research on GNSS spoofing resilience can be broadly categorized into signal-level defenses, estimator-level integrity monitoring, resilient multi-sensor localization, and data-driven inference. Comprehensive surveys of GNSS spoofing vulnerabilities and countermeasures are provided in \cite{Psiaki2016SpoofingSurvey,BorhaniDarian2022Review, Suo2022LocationCyberCAV}, documenting both the susceptibility of civil GNSS signals to adversarial manipulation and the range of  countermeasures developed for navigation and connected-vehicle systems.

At the signal-processing layer, spoofing detection methods analyze distortions in received power, correlation peaks, direction-of-arrival measurements, and Doppler characteristics. Early experimental demonstrations established the feasibility of GNSS spoofing and motivated the development of signal-level defenses \cite{Humphreys2008Assessing}, while subsequent studies characterized the conditions required to successfully mislead receivers \cite{Tippenhauer2011Requirements}. More recent work has examined slowly varying attacks designed to remain compatible with multiple anti-spoofing checks and effective spoofing conditions for vehicle-mounted multi-sensor-fusion systems \cite{Gao2022SlowSpoofing, Chang2023SpoofingMSF}. These approaches are effective for identifying externally manipulated GNSS signals, but they primarily operate at the receiver-signal interface and do not address how spoof-induced measurement corruption propagates through recursive navigation estimators to generate the residual trajectories used in estimator-level decision making.

Within navigation estimators, integrity monitoring techniques exploit the statistical properties of measurement residuals generated by recursive filters. Classical Kalman filtering theory provides the foundation for residual- and innovation-based consistency analysis within recursive estimators \cite{Kalman1960Filtering,BarShalom2001Estimation,Anderson1979OptimalFiltering}, while nonlinear extensions such as the Unscented Kalman Filter retain this prediction--measurement structure in nonlinear navigation systems \cite{Julier1997Unscented}. Recent vehicular localization studies have used residual information for fault detection and exclusion in GPS/dead-reckoning fusion \cite{Liu2023ResidualFDE} and for Doppler-based integrity monitoring and GNSS spoofing detection \cite{Zhou2025DopplerRAIM}. Residual-based monitoring is also sufficiently central to spoofing defense that slowly varying attacks have been designed specifically to remain below residual-based detection thresholds in tightly coupled GNSS/IMU systems \cite{Gao2022SlowSpoofing}. Although these approaches exploit residual information for consistency assessment, fault or spoofing detection, and measurement rejection, they do not treat the finite residual trajectory as an estimator-induced response from which the parameters governing the underlying spoofing process are inferred.

Recent GNSS-denied and degraded-navigation frameworks increasingly rely on tightly- and loosely-coupled multi-sensor fusion architectures that integrate GNSS with inertial, visual, LiDAR, radar, and SLAM-based measurements to preserve localization robustness under unreliable GNSS conditions \cite{Wang2025SensorFusionReview, He2023GNSSINSSurvey, Jarraya2025GNSSDeniedReview, Bijjahalli2021HighIntegrityAV, Chiang2020RefreshedSLAM}. These systems commonly embed recursive estimation and covariance-aware fusion directly within multi-modal state-estimation pipelines \cite{Ghanizadegan2025QNUKF, gao2024robust,Yusefi2024GDVIO, Barbieri2024CooperativeLiDAR,Cao2023CSLAM, Jo2012IMMVehiclePositioning, Ju2022SceneAwareOdometry}. Their primary objective, however, is resilient state estimation through cross-modal redundancy, adaptive weighting, and estimator-level mitigation rather than recovering the parameters governing the underlying spoofing process.

More recently, data-driven approaches have been explored for spoof detection and attack identification using signal-domain features, residual statistics, and trajectory-level inconsistencies \cite{mohammadi2025gps,10959070}. Beyond attack detection, spoofing-onset localization has been investigated to estimate when measurement corruption begins, providing temporal characterization of the attack \cite{OwusuAmbrose2026OnsetLocalization}. In vehicular navigation, learning-based methods have further exploited temporal sensor and trajectory information for GNSS spoofing detection and secure localization \cite{Dasgupta2022SensorFusionGNSS,Yang2023GPSSpoofingLFD,Chen2025SecurePositionGPS,Qian2026MissingSensorSpoofing}, while Transformer-based models have used historical GNSS/INS sequences to sustain positioning during GNSS outages \cite{Wang2024OSSTransformer}. These studies demonstrate the value of sequential vehicle information for attack detection and navigation-state inference, but do not address recovery of spoofing-process parameters from estimator-generated residual trajectories.

Despite differences in sensing modality, estimator architecture, and learning methodology, existing GNSS spoofing-resilience approaches primarily address the forward effects of spoofing through signal-level detection, estimator integrity monitoring, resilient state estimation, or data-driven detection and prediction. Across these directions, estimator residual sequences are treated principally as diagnostic signals for detecting, mitigating, or classifying spoofing events rather than as estimator-induced responses from which the parameters governing the underlying spoofing process can be inferred. Consequently, considerably less attention has been devoted to the inverse problem of recovering the parameters governing the underlying spoofing process directly from finite estimator-generated residual trajectories.

\section{System Model and Inverse Problem Formulation}
\label{sec:formulation}

Consider a vehicle localization system governed by the following nonlinear discrete-time stochastic state-space model:
\begin{equation}
\mathbf{s}_{k+1}=f_{proc}(\mathbf{s}_k,\mathbf{u}_k)+\mathbf{w}_k,\qquad 
\mathbf{w}_k \sim \mathcal{N}(\mathbf{0},\mathbf{Q})
\label{eq:process}
\end{equation}
\begin{equation}
\mathbf{z}_k = h_{meas}(\mathbf{s}_k) + \mathbf{r}_k + \mathbf{b}_k, \qquad 
\mathbf{r}_k \sim \mathcal{N}(\mathbf{0},\mathbf{R})
\label{eq:measurement_model}
\end{equation}
where $\mathbf{s}_k \in \mathbb{R}^n$ is the $n$-dimensional system state, $\mathbf{u}_k \in \mathbb{R}^2$  denotes the control input vector, and $\mathbf{z}_k \in \mathbb{R}^m$ is the $m$-dimensional measurement vector. The functions $f_{proc}(\cdot)$ and $h_{meas}(\cdot)$ define the state-transition and measurement models,
respectively, as discussed in \cite{BarShalom2001Estimation}. The process and measurement noises are zero-mean Gaussian with covariances $\mathbf{Q}$ and $\mathbf{R}$. The term $\mathbf{b}_k \in \mathbb{R}^m$ represents an adversarial measurement bias. Under nominal conditions, $\mathbf{b}_k = \mathbf{0}$. During spoofing, the bias evolves according to a parametric temporal model
\begin{equation}
\mathbf{b}_k = g(k;\boldsymbol{\theta}),
\label{eq:bias_model}
\end{equation}
where $\boldsymbol{\theta} \in \boldsymbol{\Theta} \subset \mathbb{R}^m$ parameterizes the spoofing profile, and $g(k;\boldsymbol{\theta})$ defines the time evolution of the injected bias. For a specified spoofing profile and onset, the bias sequence
$\{\mathbf{b}_k\}$ is determined by the parameter vector $\boldsymbol{\theta}$.

Let $\hat{\mathbf{s}}_{k|k-1}$ denote the predicted state  produced by a nonlinear recursive estimator, and let 
\begin{equation}
\hat{\mathbf{z}}_{k|k-1}=h_{meas}(\hat{\mathbf{s}}_{k|k-1})
\end{equation}
denote the corresponding predicted measurement. The measurement residual is
\begin{equation}
\boldsymbol{\nu}_k = \mathbf{z}_k - \hat{\mathbf{z}}_{k|k-1}.
\label{eq:residual}
\end{equation}
Substituting equations \eqref{eq:measurement_model} and \eqref{eq:bias_model} into \eqref{eq:residual} yields
\begin{equation}
\boldsymbol{\nu}_k = h_{meas}(\mathbf{s}_k) - \hat{\mathbf{z}}_{k|k-1} + \mathbf{r}_k + g(k;\boldsymbol{\theta}).
\label{eq:residual_expanded}
\end{equation}
The estimator updates its state according to
\begin{equation}
\hat{\mathbf{s}}_{k|k} = \hat{\mathbf{s}}_{k|k-1} + \mathbf{K}_k \boldsymbol{\nu}_k,
\label{eq:update}
\end{equation}
where $\mathbf{K}_k$ denotes the estimator gain. The updated estimate is then propagated one step forward through the system dynamics to obtain the prediction at time $k+1$:
\begin{equation}
\hat{\mathbf{s}}_{k+1|k}=f_{proc}(\hat{\mathbf{s}}_{k|k},\mathbf{u}_k).
\label{eq:update_2}
\end{equation}

For a fixed observation window of $T$ consecutive residual samples, estimator structure, initial state estimate and covariance, spoofing profile and onset, and input sequence, repeated application of the recursive update equations \eqref{eq:update}--\eqref{eq:update_2} induces the finite-horizon estimator-induced residual mapping
\begin{equation}
\mathcal F_T(\boldsymbol{\theta}) = \mathbb E\!\left[\boldsymbol{\nu}_{1:T}^{\mathrm{obs}}\mid\boldsymbol{\theta}\right], \qquad \mathcal F_T:\Theta\rightarrow\mathbb R^{mT}.
\label{eq:forward_operator}
\end{equation}
Through the closed-loop estimator recursion, the injected bias $g(k;\boldsymbol{\theta})$ affects subsequent state predictions and thereby influences future residuals, so that $\mathcal F_T$ captures the temporally coupled relationship between the spoofing process and the resulting residual trajectory.

Let
\begin{equation}
\boldsymbol{\nu}_{1:T}^{\mathrm{obs}}=[\boldsymbol{\nu}_1^\top,\boldsymbol{\nu}_2^\top,\ldots,\boldsymbol{\nu}_T^\top]^\top
\in \mathbb R^{mT}
\label{eq:stacked_residual}
\end{equation}
denote the stacked vector of residuals observed in the observation window. The corresponding estimator-induced observation admits the decomposition
\begin{equation}
\boldsymbol{\nu}_{1:T}^{\mathrm{obs}}=\mathcal F_T(\boldsymbol{\theta})+\boldsymbol\epsilon_{1:T},
\label{eq:observation_model}
\end{equation}
where \(\boldsymbol\epsilon_{1:T}\in\mathbb R^{mT}\) denotes the deviation of the observed residual trajectory from the mean estimator-induced response \(\mathcal F_T(\boldsymbol{\theta})\) due to process and measurement uncertainty. Consequently, \(\mathbb E\!\left[\boldsymbol\epsilon_{1:T}\,\middle|\,\boldsymbol{\theta}\right]=\mathbf 0.\) Furthermore, 
\begin{equation}
\boldsymbol{\Sigma}_{1:T} = \operatorname{Cov} \!\left(\boldsymbol\epsilon_{1:T}\right)\in\mathbb R^{mT\times mT},
\label{eq:stacked_covariance}
\end{equation}
where $\boldsymbol{\Sigma}_{1:T}$ denotes the covariance of the stacked residual perturbation assumed fixed, positive definite, and independent of the spoofing parameters.

Given a finite residual observation $\boldsymbol{\nu}_{1:T}^{\mathrm{obs}}$, the inverse problem is to recover the spoofing parameter vector $\boldsymbol{\theta}$ through the estimator-induced mapping $\mathcal F_T$. Assuming the residual perturbation satisfies
\begin{equation}
\boldsymbol\epsilon_{1:T}\sim\mathcal N \!\left(\mathbf 0,\boldsymbol{\Sigma}_{1:T}\right),
\label{eq:gaussian_perturbation}
\end{equation}
the observation model \eqref{eq:observation_model} defines a Gaussian likelihood for the residual observation. Recovering $\boldsymbol{\theta}$ therefore reduces to a maximum-likelihood estimation problem, yielding
\begin{equation}
\hat{\boldsymbol{\theta}}=\arg\min_{\boldsymbol{\theta}\in\Theta}\left(\boldsymbol{\nu}_{1:T}^{\mathrm{obs}}-\mathcal F_T(\boldsymbol{\theta})\right)^\top
\boldsymbol{\Sigma}_{1:T}^{-1}\left(\boldsymbol{\nu}_{1:T}^{\mathrm{obs}}-\mathcal F_T(\boldsymbol{\theta})\right),
\label{eq:inverse_problem}
\end{equation}

\section{Methodology}
\label{sec:method}

In this section, we analyze the finite-window recoverability of the estimator-induced inverse problem and present direct model-based optimization and supervised learning approaches for estimating spoofing parameters from residual trajectories.

\subsection{Inverse Problem Conditioning and Recoverability}

The ability to uniquely identify the spoofing parameter vector from a finite residual trajectory depends on the properties of the estimator-induced mapping \(\mathcal F_T\). In the absence of noise, exact recovery requires that \(\mathcal F_T\) be injective so that distinct parameter values generate distinct residual trajectories. However, because \(\mathcal F_T\) arises through nonlinear recursive estimator dynamics, different spoofing realizations may induce similar residual trajectories over finite observation windows, introducing ambiguity into the inverse problem.

For two parameter vectors \(\boldsymbol{\theta}_1,\boldsymbol{\theta}_2\in\boldsymbol{\Theta}\), finite-window trajectory separation is quantified by
\begin{equation}
D_T(\boldsymbol{\theta}_1,\boldsymbol{\theta}_2) = \left\|\mathcal F_T(\boldsymbol{\theta}_1)-\mathcal F_T(\boldsymbol{\theta}_2)\right\|_2^2
\label{eq:DT}
\end{equation}
which measures the discrepancy between the corresponding residual trajectories. Under the Gaussian observation model in \eqref{eq:observation_model}--\eqref{eq:gaussian_perturbation}, distinguishability depends on trajectory separation relative to the residual uncertainty and is characterized by
\begin{equation}
\Delta_T(\boldsymbol{\theta}_1,\boldsymbol{\theta}_2) = (\mathcal{F}_T(\boldsymbol{\theta}_1)-\mathcal{F}_T(\boldsymbol{\theta}_2))^\top
\boldsymbol{\Sigma}_{1:T}^{-1}
(\mathcal{F}_T(\boldsymbol{\theta}_1)-\mathcal{F}_T(\boldsymbol{\theta}_2)),
\label{eq:DeltaT}
\end{equation}
which corresponds to the Mahalanobis separation between residual trajectories.
Even when $\mathcal{F}_T(\boldsymbol{\theta}_1) \neq \mathcal{F}_T(\boldsymbol{\theta}_2)$, a small $\Delta_T(\boldsymbol{\theta}_1,\boldsymbol{\theta}_2)$ indicates substantial overlap between the corresponding residual distributions, making reliable parameter discrimination difficult in the presence of noise.

While $\Delta_T(\boldsymbol{\theta}_1,\boldsymbol{\theta}_2)$ characterizes global separability, it does not describe how small perturbations in $\boldsymbol{\theta}$ affect the residual trajectory locally. To analyze local recoverability, we consider a first-order expansion of the estimator-induced mapping for a small parameter perturbation $\delta\boldsymbol{\theta}$:
\begin{equation}
\mathcal{F}_T(\boldsymbol{\theta} + \delta\boldsymbol{\theta})\approx
\mathcal{F}_T(\boldsymbol{\theta}) + \mathbf{J}_T(\boldsymbol{\theta})\,\delta\boldsymbol{\theta},
\label{eq:Estimator_local}
\end{equation}
where
\begin{equation}
\mathbf{J}_T(\boldsymbol{\theta}) = \frac{\partial \mathcal{F}_T(\boldsymbol{\theta})}{\partial \boldsymbol{\theta}}
\label{eq:Jacobian}
\end{equation}
denotes the Jacobian of the residual trajectory with respect to the spoofing parameters. Evaluating \eqref{eq:DeltaT} at the pair $(\boldsymbol{\theta}, \boldsymbol{\theta}+\delta\boldsymbol{\theta})$ and substituting the first-order expansion \eqref{eq:Estimator_local} yields
\begin{equation}
\Delta_T(\boldsymbol{\theta}, \boldsymbol{\theta}+\delta\boldsymbol{\theta})\approx\delta\boldsymbol{\theta}^\top \mathbf{J}_T(\boldsymbol{\theta})^\top \boldsymbol{\Sigma}_{1:T}^{-1} \mathbf{J}_T(\boldsymbol{\theta})
\delta\boldsymbol{\theta}.
\label{eq:Delta_quadratic}
\end{equation}
This local approximation shows that recoverability depends on the degree to which perturbations in the spoofing parameters remain observable through the finite-window residual trajectory. We therefore define
\begin{equation}
\bm{\mathcal I}_T(\boldsymbol{\theta})=\mathbf{J}_T(\boldsymbol{\theta})^\top\boldsymbol{\Sigma}_{1:T}^{-1}\mathbf{J}_T(\boldsymbol{\theta}),
\label{eq:InfoMatrix}
\end{equation}
which characterizes the local sensitivity of the residual trajectory to spoofing-parameter perturbations relative to the observation uncertainty. The following theorem establishes a sufficient condition for local identifiability and a corresponding bound on finite-window distinguishability.

\begin{theorem}[Finite-Window Local Recoverability]
\label{thm:local_recoverability}
Let $\mathcal F_T:\boldsymbol{\Theta}\subset\mathbb R^m \rightarrow\mathbb R^{mT}$ be continuously differentiable in a neighborhood of an interior point $\boldsymbol{\theta}^*\in\boldsymbol{\Theta}$, and assume that $\boldsymbol{\Sigma}_{1:T}\succ0$ is fixed. If $\mathbf{J}_T(\boldsymbol{\theta}^*)$ has full column rank, then $\mathcal F_T$ is locally injective at $\boldsymbol{\theta}^*$. Furthermore, for all sufficiently small admissible perturbations $\delta\boldsymbol{\theta}$,
\begin{equation}
\Delta_T(\boldsymbol{\theta}^*,\boldsymbol{\theta}^*+\delta\boldsymbol{\theta})\geq\frac{1}{2}\lambda_{\min}\bigl(\bm{\mathcal I}_T(\boldsymbol{\theta}^*)\bigr)\|\delta\boldsymbol{\theta}\|_2^2,
\label{eq:local_recoverability_bound}
\end{equation}
where $\lambda_{\min}(\bm{\mathcal I}_T(\boldsymbol{\theta}^*))>0$.
\end{theorem}

\begin{IEEEproof}
Positive definiteness of $\boldsymbol{\Sigma}_{1:T}$ and full column rank of $\mathbf{J}_T(\boldsymbol{\theta}^*)$ imply $\bm{\mathcal I}_T(\boldsymbol{\theta}^*)\succ0$. By \eqref{eq:Estimator_local} and \eqref{eq:DeltaT},
\begin{equation}
\Delta_T(\boldsymbol{\theta}^*,\boldsymbol{\theta}^*+\delta\boldsymbol{\theta}) = \delta\boldsymbol{\theta}^\top\bm{\mathcal I}_T(\boldsymbol{\theta}^*)\delta\boldsymbol{\theta} + o(\|\delta\boldsymbol{\theta}\|_2^2).
\label{eq:local_distinguishability_expansion}
\end{equation}
The quadratic term is bounded below by $\lambda_{\min}(\bm{\mathcal I}_T(\boldsymbol{\theta}^*))\|\delta\boldsymbol{\theta}\|_2^2$.
For sufficiently small $\delta\boldsymbol{\theta}$, the higher-order remainder has absolute value at most half this bound, yielding \eqref{eq:local_recoverability_bound}. Local injectivity follows from continuous differentiability of $\mathcal F_T$ and full column rank of $\mathbf{J}_T(\boldsymbol{\theta}^*)$.
\end{IEEEproof}

A singular $\bm{\mathcal I}_T(\boldsymbol{\theta})$ indicates parameter directions with no first-order residual sensitivity, although this does not necessarily imply non-identifiability of the nonlinear mapping. Small positive eigenvalues, by contrast, indicate weak local distinguishability.

\subsection{Direct Model-Based Inference}
\label{subsec:direct_model_based}
Direct model-based inference estimates the spoofing parameter vector by numerically solving the maximum-likelihood inverse problem in \eqref{eq:inverse_problem}. To facilitate its numerical optimization, the covariance-weighted objective is expressed as an equivalent nonlinear least-squares problem.

Let
\begin{equation}
\boldsymbol{\Sigma}_{1:T}=\mathbf{L}_{\Sigma}\mathbf{L}_{\Sigma}^{\top}
\label{eq:direct_cov_factorization}
\end{equation}
denote the Cholesky factorization of the stacked residual covariance, where $\mathbf{L}_\Sigma$ is lower triangular. The corresponding whitened residual-trajectory mismatch is defined as
\begin{equation}
\mathbf{\widetilde e}_T(\boldsymbol{\theta}) = \mathbf{L}_{\Sigma}^{-1}\left[\boldsymbol{\nu}_{1:T}^{\mathrm{obs}}-\mathcal F_T(\boldsymbol{\theta})
\right].
\label{eq:direct_whitened_mismatch}
\end{equation}
The maximum-likelihood estimate is therefore equivalently obtained from
\begin{equation}
\hat{\boldsymbol{\theta}} = \arg\min_{\boldsymbol{\theta}\in\Theta}\left\|\mathbf{\widetilde e}_T(\boldsymbol{\theta})\right\|_2^2.
\label{eq:direct_model_based_objective}
\end{equation}

Because the whitened residual mismatch depends nonlinearly on $\boldsymbol{\theta}$, the objective is minimized using successive local first-order approximations. At iteration $i$, with current parameter estimate $\boldsymbol{\theta}^{(i)}$, the whitened mismatch is locally approximated as
\begin{equation}
\widetilde e_T\!\left(\boldsymbol{\theta}^{(i)}+\delta\boldsymbol{\theta}\right)\approx\mathbf{\widetilde e}_T\!\left(\boldsymbol{\theta}^{(i)}\right)
+ \mathbf{G}_T\!\left(\boldsymbol{\theta}^{(i)}\right)\delta\boldsymbol{\theta},
\label{eq:direct_local_residual_model}
\end{equation}
where
\begin{equation}
\mathbf{G}_T(\boldsymbol{\theta}) = \frac{\partial\mathbf{\widetilde e}_T(\boldsymbol{\theta})}{\partial\boldsymbol{\theta}} = -\mathbf{L}_{\Sigma}^{-1}\mathbf{J}_T(\boldsymbol{\theta}).
\label{eq:direct_parameter_jacobian}
\end{equation}
Accordingly,
\begin{equation}
\mathbf{G}_T^{\top}(\boldsymbol{\theta})\mathbf{G}_T(\boldsymbol{\theta}) = \mathbf{J}_T^{\top}(\boldsymbol{\theta})\boldsymbol{\Sigma}_{1:T}^{-1}\mathbf{J}_T(\boldsymbol{\theta}) = \bm{\mathcal I}_T(\boldsymbol{\theta}),
\label{eq:direct_information_equivalence}
\end{equation}
showing that the local quadratic model of the whitened least-squares objective is governed by the recoverability information matrix in \eqref{eq:InfoMatrix}.

To improve robustness against local minima, the optimization is initialized using a coarse-to-fine multistart strategy \cite{rinnooy1987stochastic}. A deterministic candidate set $\mathcal G\subset\boldsymbol{\Theta}$ is first evaluated using the objective in \eqref{eq:direct_model_based_objective}. The $N_s$ candidates attaining the smallest objective values are retained as initialization points for subsequent local refinement. We consider two local refinement methods.

\paragraph{Projected Damped Gauss--Newton (PDGN)}
Local refinement is performed using a projected damped Gauss--Newton method. The search direction is computed from the Levenberg--Marquardt damped Gauss--Newton normal equations \cite{more2006levenberg},
\begin{equation}
\left[
\mathbf{G}_T^{\top}\left(\boldsymbol{\theta}^{(i)}\right)\mathbf{G}_T\left(\boldsymbol{\theta}^{(i)}\right)+\lambda_i \mathbf{I}\right]\delta\boldsymbol{\theta}^{(i)}=-\mathbf{G}_T^{\top}\left(\boldsymbol{\theta}^{(i)}\right)\mathbf{\widetilde e}_T\left(\boldsymbol{\theta}^{(i)}\right),
\label{eq:direct_GN_system}
\end{equation}
where $\lambda_i\ge0$ is the damping parameter that regularizes the Gauss--Newton system and, as it increases, produces a search direction increasingly aligned with the negative gradient.  The candidate update is
\begin{equation}
\boldsymbol{\theta}^{(i+1)}=\Pi_{\Theta}\left(\boldsymbol{\theta}^{(i)}+\alpha_i\delta\boldsymbol{\theta}^{(i)}\right),
\label{eq:direct_GN_update}
\end{equation}
where $\Pi_{\Theta}$ denotes projection onto the admissible parameter set. The step length is determined using an Armijo backtracking line search \cite{armijo1966minimization}, which is initialized with a full step and successively reduced until the Armijo sufficient-decrease condition is satisfied. If no acceptable step is obtained for the current damping value, the damping parameter is increased and the search direction is recomputed. Following an accepted step, the damping parameter is reduced before the next iteration.

\paragraph{Bounded Trust-Region Reflective (BTRF)}
Trust-region refinement is performed using a bounded trust-region reflective nonlinear least-squares method \cite{nocedal2006numerical}. At each iteration the local step is obtained by approximately solving
\begin{equation}
\delta\boldsymbol{\theta}^{(i)} = \arg\min_{\delta\boldsymbol{\theta}}\left\|\mathbf{\widetilde e}_T\!\left(\boldsymbol{\theta}^{(i)}\right)+
\mathbf{G}_T\!\left(\boldsymbol{\theta}^{(i)}\right)\delta\boldsymbol{\theta}\right\|_2^2
\label{eq:direct_TR_local_problem}
\end{equation}
subject to
\begin{equation}
\boldsymbol{\theta}^{(i)}+\delta\boldsymbol{\theta}\in\Theta.
\label{eq:direct_TR_constraints}
\end{equation}
The optimization is performed within a bounded trust region whose radius is managed internally by the reflective trust-region algorithm according to the agreement between the reduction predicted by the local quadratic model and the reduction obtained from evaluation of the nonlinear forward mapping.

For either local refinement strategy, let $\hat{\boldsymbol{\theta}}^{(1)},\ldots,\hat{\boldsymbol{\theta}}^{(N_s)}$ denote the resulting locally refined parameter estimates. The final estimate is selected as

\begin{equation}
\hat{\boldsymbol{\theta}}=\operatorname*{arg\,min}_{\boldsymbol{\theta} \in\{\hat{\boldsymbol{\theta}}^{(1)},\ldots,\hat{\boldsymbol{\theta}}^{(N_s)}\}}
\left\|\widetilde e_T(\boldsymbol{\theta})\right\|_2^2.
\label{eq:direct_multistart_selection}
\end{equation}

\subsection{Learning-Based Inference}
\label{subsec:Learned_inverse_model}

Learning-based inference approximates the estimator-induced inverse mapping from supervised examples of residual trajectories and their corresponding spoofing parameters. Rather than solving the nonlinear inverse problem independently for each observation, the learned estimator predicts spoofing parameters directly from the observed residual trajectory. The learned formulation comprises residual feature representation, learned inverse estimation, and supervised parameter learning.

\subsubsection{Residual Feature Representation for Inverse Estimation}
\label{subsec:Residual_Representation}
To construct a supervised inverse mapping, the observed residual trajectory  $\boldsymbol{\nu}_{1:T}^{\mathrm{obs}}$ is transformed into a structured feature representation suitable for statistical learning. To capture the residual characteristics governing spoofing-parameter recoverability, each residual observation is augmented with complementary descriptors of the residual behavior and the corresponding estimator response. At each time step $k$, we define the feature vector
\begin{equation}
\mathbf{x}_k = [\boldsymbol{\nu}_k,\ \|\boldsymbol{\nu}_k\|_2^2,\ \boldsymbol{\nu}_k-\boldsymbol{\nu}_{k-1},\ \zeta_k,\ \eta_k]^\top
\in\mathbb R^d.
\label{eq:feature}
\end{equation}

The residual vector $\boldsymbol{\nu}_k$ preserves the primary estimator discrepancy signal generated by the spoofing process. The residual energy $\|\boldsymbol{\nu}_k\|_2^2$ summarizes the overall level of estimator mismatch, while the temporal differences $\boldsymbol{\nu}_k-\boldsymbol{\nu}_{k-1}$ capture local residual evolution induced by the recursive estimator dynamics. The normalized innovation squared (NIS) statistic $\zeta_k$ characterizes covariance-normalized innovation consistency, and the covariance trace $\eta_k$ summarizes the evolution of estimator uncertainty. These descriptors provide a structured observation sequence for spoofing-parameter inference.
The resulting feature sequence matrix is
\begin{equation}
\mathbf{X}=[\mathbf{x}_1,\dots,\mathbf{x}_T]^\top
\in\mathbb R^{T\times d}.
\label{eq:sequence_matrix}
\end{equation}

\subsubsection{Learned Inverse Estimation}
\label{subsec:learned_inverse_estimation}
The learning-based approach approximates the inverse mapping in \eqref{eq:inverse_problem} as 
\begin{equation}
\hat{\boldsymbol{\theta}}=\Phi_\psi(\mathbf{X}),
\qquad
\Phi_\psi:\mathbb{R}^{T\times d}\rightarrow\mathbb{R}^{m},
\label{eq:learned_inverse_model}
\end{equation}
where $\Phi_\psi(\cdot)$ denotes a parameterized inverse mapping from the residual feature sequence $\mathbf{X}$ to the estimated spoofing-parameter vector $\hat{\boldsymbol{\theta}}$, and $\psi$ represents the learnable parameters of the inverse estimator. The mapping $\Phi_\psi(\cdot)$ is realized through two successive stages: representation construction and parameter reconstruction:
\begin{equation}
q=f_{\mathrm{rep}}(\mathbf{X}),\qquad
\hat{\boldsymbol{\theta}}=g_\psi(q),
\label{eq:inverse_model_decomposition}
\end{equation}
where $f_{\mathrm{rep}}(\cdot)$ constructs a representation of the residual-feature sequence suitable for spoofing-parameter inference, and $g_\psi(\cdot)$ maps the resulting representation $q$ to the spoofing-parameter estimate $\hat{\boldsymbol{\theta}}$.

\paragraph{Fixed-Window Statistical Regression}

Fixed-window statistical regression assumes that the complete observation window constitutes a sufficient representation for spoofing-parameter inference. Accordingly, the representation operator expresses the observation window as a single finite-dimensional regression vector,
\begin{equation}
f_{\mathrm{rep}}(\mathbf{X})=q, \qquad q\in\mathbb R^{Td}, \end{equation}
where
\begin{equation}
q = \begin{bmatrix} \mathbf{x}_1^\top& \mathbf{x}_2^\top& \cdots& \mathbf{x}_T^\top \end{bmatrix}^{\top}.
\end{equation}
The spoofing-parameter estimate is subsequently obtained according to \eqref{eq:inverse_model_decomposition}, where $g_\psi:\mathbb R^{Td}\rightarrow\mathbb R^p$ denotes a supervised multivariate regression model. This representation assigns each time--feature pair a fixed coordinate within the regression input, thereby preserving its temporal position throughout the observation window.

\paragraph{Sequence-Learning Realization}

Sequence-learning estimators realize the representation operator through successive stages of feature encoding and temporal representation learning:
\begin{equation}
p_k=f_{\mathrm{enc}}^\psi(\mathbf{x}_k),\qquad
f_{\mathrm{rep}}(\mathbf{X})=
f_{\mathrm{temp}}^\psi(p_{1:T}),
\label{eq:sequence_representation}
\end{equation}
where $f_{\mathrm{enc}}^\psi(\cdot)$ maps each residual-derived observation to a latent representation and $f_{\mathrm{temp}}^\psi(\cdot)$ constructs the sequence representation from the encoded observations. The sequence-learning architectures differ in how they implement the temporal operator $f_{\mathrm{temp}}^\psi(\cdot)$.

\noindent\textit{b.1) Recursive Temporal Estimation:}
Recursive temporal estimation assumes that spoofing-dependent information accumulates progressively across the residual sequence. Accordingly, the temporal operator is realized through recursive state updates
\begin{equation}
c_k=\mathcal{R}_\psi(p_k,c_{k-1}),
\qquad k=1,\ldots,T,
\label{eq:recurrent_operator}
\end{equation}
where $\mathcal{R}_\psi(\cdot)$ denotes a recurrent temporal transition operator \cite{Hochreiter1997LSTM} and $c_k$ is the recurrent state. The resulting temporal representation is obtained from the terminal recurrent state:
\begin{equation}
f_{\mathrm{temp}}^\psi(p_{1:T})=c_T.
\label{eq:recurrent_summary}
\end{equation}
The terminal recurrent state summarizes the encoded observation sequence by progressively accumulating spoofing-dependent information over time.

\noindent\textit{b.2) Local Receptive-Field Temporal Estimation:}
Local receptive-field temporal estimators assume that spoofing-dependent residual structure is primarily expressed through localized temporal interactions within finite neighborhoods of the observation window. To capture these localized interactions, temporal states are computed as
\begin{equation}
\ell_k=
\sum_{i=0}^{r-1}
W_i p_{k-i},
\label{eq:local_temporal_operator}
\end{equation}
where $r$ denotes the receptive-field width, $\{W_i\}$ denote learnable convolutional kernel operators acting on neighboring encoded residual representations, and $\ell_k$ denotes the resulting localized temporal state at time $k$. The temporal operator is then realized through aggregation of the localized temporal states:
\begin{equation}
f_{\mathrm{temp}}^\psi(p_{1:T})=\rho_{sequence}(\ell_{1:T}),
\label{eq:local_temporal_summary}
\end{equation}
where $\rho_{sequence}(\cdot)$ denotes a sequence aggregation operator. Localized receptive fields emphasize neighborhood interactions, allowing spoofing-dependent temporal patterns to be extracted from finite regions of the encoded residual sequence.

\noindent\textit{b.3) Global Dependency Temporal Estimation:}
Global dependency temporal estimation assumes that spoofing-dependent information may arise from interactions between arbitrary locations within the observation window. Accordingly, the temporal operator is realized through self-attention applied to the encoded residual sequence. For an encoded sequence representation \(H=[p_1,\ldots,p_T]^\top,\) the attention interaction is written as
\begin{equation}
\mathrm{Attn}(H)=\mathrm{softmax}\left(\frac{\mathbf{Q}_a\mathbf{K}_a^\top}{\sqrt{d_a}}\right)
\mathbf{V}_a,
\label{eq:self_attention_operator}
\end{equation}
where \(\mathbf{Q}_a, \mathbf{K}_a, \mathbf{V}_a\) are the query, key, and value matrices of attention \cite{Vaswani2017Attention} corresponding to linear projections of the encoded residual sequence, and \(d_a\) denotes the query-key embedding dimension used for attention scaling. The temporal operator is then defined by
\begin{equation}
f_{\mathrm{temp}}^\psi(p_{1:T})=\rho_{\mathrm{sequence}}\bigl(\mathrm{Attn}(H)\bigr),
\label{eq:attention_temporal_summary}
\end{equation}
where \(\rho_{\mathrm{sequence}}(\cdot)\) denotes a sequence aggregation operator. Sequence-wide attention enables encoded observations to interact irrespective of their temporal separation, allowing long-range dependencies within the residual trajectory to contribute directly to spoofing-parameter inference.

\subsubsection{Inverse-Estimation Criterion}
The inverse estimator parameters $\psi$ are learned from supervised residual-trajectory and spoofing-parameter pairs $(\mathbf{X},\boldsymbol{\theta})$ by minimizing the mean-squared prediction error
\begin{equation}
\mathcal{L}_{\boldsymbol{\theta}}=\|\boldsymbol{\theta}-\Phi_\psi(\mathbf{X})\|_2^2 ,
\label{eq:param_loss}
\end{equation}
where $\Phi_\psi(\mathbf{X})$ denotes the spoofing-parameter estimate produced by the inverse estimator. Minimizing \eqref{eq:param_loss} trains the parameterized inverse mapping to recover spoofing parameters from the observed residual trajectory.

\section{Experimental Setup}
\label{sec:experiments}
This section describes the experimental design used to evaluate the recoverability of spoofing parameters from estimator residual sequences. 

\subsection{Data Source and Measurement Construction}
\label{subsec:data_construction}
Experiments are conducted using trajectory segments extracted from the KITTI driving dataset \cite{geiger2013vision}, a publicly available autonomous-driving benchmark containing synchronized vehicle localization, inertial sensing, LiDAR, and camera measurements collected in urban driving environments. Ground-truth vehicle positions in the East--North plane are obtained from the KITTI raw data. Nominal GNSS position measurements are generated by adding zero-mean Gaussian noise to these positions. Spoofed measurements are obtained by superimposing the parameterized spoofing bias process onto the nominal measurements.

Two parametric spoofing processes are considered for the bias model $g(k;\boldsymbol{\theta})$. Let $k_{\mathrm{on}}$ denote the discrete-time index at which the spoofing process begins. For a step attack, the spoofing bias is modeled as
\begin{equation}
g(k;\boldsymbol{\theta})=
\begin{cases}
\mathbf{0}, & k<k_{\mathrm{on}},\\
\boldsymbol{\theta}, & k\ge k_{\mathrm{on}},
\end{cases}
\end{equation}
where $\boldsymbol{\theta}\in\mathbb{R}^{2}$ denotes the constant East--North bias vector. For a ramp attack, the bias evolves linearly after spoof onset according to
\begin{equation}
g(k;\boldsymbol{\theta})=
\begin{cases}
\mathbf{0}, & k<k_{\mathrm{on}},\\
(k-k_{\mathrm{on}})\Delta t\,\boldsymbol{\theta}, & k\ge k_{\mathrm{on}},
\end{cases}
\end{equation}
where $\boldsymbol{\theta}\in\mathbb{R}^{2}$ denotes the constant East--North drift-rate vector (m/s) and $\Delta t$ is the sampling interval. Bias directions are defined relative to the local vehicle heading at spoof onset and resolved into East--North components. Table~\ref{tab:measurement_numeric} summarizes the numerical parameter ranges used throughout all experiments.
\begin{table}[tbh]
\centering
\caption{Spoofing-generation and measurement parameters.}
\label{tab:measurement_numeric}
\begin{tabular}{ll}
\toprule
\textbf{Parameter} & \textbf{Specification} \\
\midrule
Trajectory duration & $\approx 30$ s \\
Sampling interval $\Delta t$ & $\approx 0.1$ s \\
Measurement noise standard deviation $\sigma$ & $0.10$--$2.00$ m \\
Step-bias parameter magnitude $\|\boldsymbol{\theta}\|_2$ & $2.0$--$12.0$ m \\
Ramp-rate parameter magnitude $\|\boldsymbol{\theta}\|_2$ & $0.20$--$2.70$ m/s \\
\bottomrule
\end{tabular}
\end{table}

\noindent
The resulting dataset contains 60,000 spoofed measurement realizations, partitioned into training, validation, and test sets containing 42,000, 9,000, and 9,000 samples, respectively. The training and validation sets are used for learning-based estimator development, whereas the test set is reserved for evaluating both the learning-based and direct model-based realizations. The test set contains spoofing realizations excluded from training and validation.

\subsection{Residual Generation}
\label{subsec:residual_model}
Residual sequences are generated using an Unscented Kalman Filter (UKF) \cite{julier2004unscented}. The estimator employs scaled sigma-point parameters $(\alpha,\beta,\kappa)=(10^{-3},2,0)$ following the scaled unscented transform formulation \cite{julier2002scaled}. State propagation is performed using a bicycle kinematic motion model \cite{kong2015kinematic}  with wheelbase $L=2.71$\,m based on the KITTI vehicle platform specification. Each spoofed measurement realization is processed by the UKF to generate the corresponding innovation residual sequence according to \eqref{eq:residual}. Fixed-length observation windows of length $T=50$ time steps are then extracted beginning at spoof onset index $k_{\mathrm{on}}$. The estimator covariance settings used for residual generation are summarized in Table~\ref{tab:ukf_config}.
\begin{table}[tbh]
\centering
\caption{UKF estimator configuration used for residual generation.}
\label{tab:ukf_config}
\setlength{\tabcolsep}{4pt}
\begin{tabular}{ll}
\toprule
\textbf{Parameter} & \textbf{Specification} \\
\midrule
State dimension $n$ & $4$ \\
Measurement dimension $m$ & $2$ \\
Sigma-point $(\alpha,\beta,\kappa)$ & $(10^{-3},2,0)$ \\
Measurement covariance $R$ & $\operatorname{diag}(2.25,2.25)\ \mathrm{m}^2$ \\
Initial covariance & $\operatorname{diag}(0.05^2,0.05^2,(0.5^\circ)^2,0.05^2)$ \\
Process covariance $Q(\Delta t)$ & $\Delta t\,\operatorname{diag}(0.05^2,0.05^2,(0.5^\circ)^2,0.8^2)$ \\
\bottomrule
\end{tabular}
\end{table}

\subsection{Inverse-Estimation Implementation}
\label{subsec:inverse_implementation}

The numerical settings for the direct model-based methods are summarized in Table~\ref{tab:direct_implementation}.
The evaluation assumes known spoofing family, onset index $k_{\mathrm{on}}$, and nominal attack-free GNSS measurements. For each candidate parameter vector, the corresponding spoofing bias is added to the nominal noisy measurements, and the UKF is rerun over the $T$-sample window from the filtered state and covariance at $k_{\mathrm{on}}-1$. The resulting residual sequence is compared with the observed spoofed residuals using fixed covariance weighting constructed from the observed innovation covariance sequence. These assumptions establish a controlled evaluation rather than a directly deployable estimation procedure.
\begin{table}[!t]
\centering
\caption{Numerical settings for the direct model-based inference methods.}
\label{tab:direct_implementation}
\renewcommand{\arraystretch}{1.1}
\begin{tabular}{@{}p{0.43\columnwidth}p{0.51\columnwidth}@{}}
\toprule
\textbf{Setting} & \textbf{Specification} \\
\midrule

\multicolumn{2}{@{}l}{\textbf{Multistart Initialization}}\\[1mm]
Admissible parameter set $\boldsymbol\Theta$ &
Step: $[-12,12]^2$ m;\newline
Ramp: $[-2.70,2.70]^2$ m/s\\
Initial candidate grid $\mathcal{G}$ & $7\times16$ magnitude--direction sampling grid\\
Retained initializations $N_s$ & 5\\

\addlinespace

\multicolumn{2}{@{}l}{\textbf{Common Numerical Settings}}\\[1mm]
Jacobian approximation &
Three-point finite differences\\
Relative finite-difference step & $10^{-4}$\\

\addlinespace

\multicolumn{2}{@{}l}{\textbf{Projected Damped Gauss--Newton}}\\[1mm]
Initial damping $\lambda_0$ & $10^{-6}$\\
Armijo parameters & $\rho=0.5,\; c=10^{-4}$\\
Maximum damping trials & 12\\
Maximum backtracking steps & 20\\
Maximum iterations & 40\\

\addlinespace

\multicolumn{2}{@{}l}{\textbf{Bounded Trust-Region Reflective}}\\[1mm]
Maximum function evaluations per refinement & 120\\
Termination tolerances & Parameter, objective, and optimality: $10^{-7}$\\

\bottomrule
\end{tabular}
\end{table}

Fixed-window regression employs ridge regression \cite{hoerl1970ridge}, support vector regression (SVR) \cite{smola2004tutorial}, random forest \cite{breiman2001random}, and XGBoost \cite{chen2016xgboost}. Sequential models comprise LSTM \cite{Hochreiter1997LSTM} for recurrent estimation, TCN \cite{Bai2018TCN}, ResNet \cite{Wang2017ResNet}, and InceptionTime \cite{Fawaz2020InceptionTime} for local temporal modeling, and TST \cite{Zerveas2021TransformerTimeSeries} and PatchTST \cite{Nie2023PatchTST} for self-attention-based estimation. Their architectural and training configurations are summarized in Table~\ref{tab:model_config}.
\begin{table}[tbh]
\centering
\caption{Model Configurations for learning-based inference.}
\label{tab:model_config}
\begin{tabular}{@{}p{0.3\columnwidth}p{0.64\columnwidth}@{}}
\toprule
\textbf{Model} & \textbf{Specification} \\
\midrule
Ridge regression & 25 regularization values, $\alpha \in [10^{-4},10^{4}]$ \\
SVR & RBF kernel, $C=10.0$, $\epsilon=0.05$ \\
Random Forest & 500 estimators, minimum leaf size $=2$ \\
XGBoost & 500 estimators, maximum depth $=4$, learning rate $=0.03$, subsample $=0.9$ \\
LSTM & 2 recurrent layers, hidden dimension $=256$, dropout $=0.2$ \\
TCN & 6 residual blocks, kernel size $=7$, dropout $=0.1$\\
ResNet & 3 residual blocks, filters $(64,128,128)$ \\
InceptionTime & 6 inception modules, bottleneck channels $=32$ \\
TST & 3 encoder layers, 16 attention heads, $d_{\mathrm{model}}=128$ \\
PatchTST & patch length $=16$, stride $=8$, 3 encoder layers, 16 attention heads \\
\bottomrule
\end{tabular}
\end{table}

Both residual-only and derived features are evaluated for each learning-based model. Neural models are trained for 40 epochs with Adam, mean squared error loss, batch size 128, and best-validation checkpoint selection. Learning rates are $10^{-3}$ for recurrent and convolutional models and $3\times10^{-4}$ for Transformers.

\subsection{Computing Environment}
All experiments were implemented in Python and conducted on a Dell Precision~3660 workstation running Microsoft Windows~11 Pro, equipped with a 12th Gen Intel\textsuperscript{\textregistered} Core\texttrademark~i7-12700K processor, 32~GB RAM, and an NVIDIA GeForce RTX~3060 GPU.

\subsection{Evaluation Protocol and Metrics}
\label{subsec:evaluation_metrics}

The experimental evaluation is organized around six complementary studies. Spoofing-parameter recovery evaluates the reconstruction accuracy of direct model-based and learning-based methods on the test set. Feedback-strength ablation isolates the role of recursive estimator feedback in the residual-generation process. Inference-time complexity compares the computational cost of the inverse-estimation methods during testing. The remaining controlled studies evaluate local parameter proximity, measurement-noise sensitivity, and temporal-misalignment sensitivity. In each controlled study, only the factor under investigation is varied while the remaining experimental conditions are held fixed.

For each evaluation instance $j$, let $\boldsymbol{\theta}_j \in \mathbb{R}^2$ denote the ground-truth parameter vector and let $\hat{\boldsymbol{\theta}}_j$ denote the corresponding estimate. The parameter error is defined as
\begin{equation}
e_j=\|\hat{\boldsymbol{\theta}}_j-\boldsymbol{\theta}_j\|_2 .
\end{equation}
For test-set parameter recovery, we evaluate the step and ramp subsets separately. Over an evaluation set of $N$ instances, we aggregate the parameter errors using the mean absolute error (MAE) and root mean square error (RMSE), given by
\begin{equation}
\mathrm{MAE}=\frac{1}{N}\sum_{j=1}^{N} e_j,\qquad
\mathrm{RMSE}=\sqrt{\frac{1}{N}\sum_{j=1}^{N} e_j^2}.
\end{equation}
To account for variation in parameter magnitude, the relative parameter error is defined as
\begin{equation}
e_j^{\mathrm{rel}}=\frac{e_j}{\|\boldsymbol{\theta}_j\|_2}.
\end{equation}
We aggregate the relative parameter errors by taking their mean (Rel.\ MAE) and divide the RMSE by the observed range of ground-truth parameter magnitudes to obtain the range-normalized RMSE (nRMSE), yielding
\begin{equation}
\begin{aligned}
\mathrm{Rel.\ MAE}
&=\frac{1}{N}\sum_{j=1}^{N} e_j^{\mathrm{rel}},\\
\mathrm{nRMSE}
&=\frac{\mathrm{RMSE}}
 {\max_{1\leq j\leq N}\|\boldsymbol{\theta}_j\|_2
  -\min_{1\leq j\leq N}\|\boldsymbol{\theta}_j\|_2}.
\end{aligned}
\label{eq:relative_error_metrics}
\end{equation}

To quantify how well nearby spoofing-parameter pairs preserve their relative separation after reconstruction, we define the pair-separation ratio as
\begin{equation}
r_{\mathrm{ps}} = \frac{\left\|\hat{\boldsymbol{\theta}}_2-\hat{\boldsymbol{\theta}}_1\right\|_2}{\left\|\boldsymbol{\theta}_2-\boldsymbol{\theta}_1\right\|_2}.
\label{eq:pair_separation_ratio}
\end{equation}
Here, $\boldsymbol{\theta}_1$ and $\boldsymbol{\theta}_2$ denote the ground-truth spoofing-parameter pair, and $\hat{\boldsymbol{\theta}}_1$ and $\hat{\boldsymbol{\theta}}_2$ denote their corresponding reconstructed estimates. Values of $r_{\mathrm{ps}}$ equal to one indicate exact preservation of the true pairwise separation. Values less than one indicate compression of the reconstructed parameter-pair separation, whereas values greater than one indicate expansion.

\section{Results and Discussions}
\label{sec:results}

\subsection{Spoofing-Parameter Recovery}

Table~\ref{tab:iid_held_test_results} reports spoofing-parameter recovery accuracy on the test set for both direct model-based and learning-based inverse-estimation realizations. Across all estimator families, both step-bias and ramp-rate parameters are recovered with finite error, demonstrating that finite residual observation windows preserve recoverable information about the underlying spoofing parameters.

Both direct model-based methods recover spoofing parameters by explicitly inverting the estimator-induced residual mapping, with projected damped Gauss--Newton and bounded trust-region reflective optimization yielding comparable errors for both spoofing profiles. Learning-based recovery exhibits greater variation across methods. Among fixed-window regressors, Ridge and SVR generally yield higher errors than the direct methods, whereas Random Forest achieves lower errors. The performance of Random Forest suggests that nonlinear ensemble regression captures relationships within the residual trajectories that are less effectively represented by linear or kernel-based regression under the evaluated conditions. Sequence-learning methods achieve further improvements, with LSTM, TCN, InceptionTime, and TST providing the lowest recovery errors for both spoofing profiles.

The derived residual representation improves parameter recovery for most learning-based methods. For Random Forest and XGBoost, Rel. MAE decreases by $13.3\%$ and $13.0\%$, respectively, for step spoofing and by $18.2\%$ and $14.3\%$ for ramp spoofing. ResNet, InceptionTime, and TST also achieve reductions of approximately $9\%$ for both profiles, whereas PatchTST deteriorates, indicating that the benefits of feature construction depend on the inference architecture.

\begin{figure}[!t]
    \centering
    \begin{subfigure}[t]{0.92\linewidth}
        \centering
        \includegraphics[width=\linewidth]{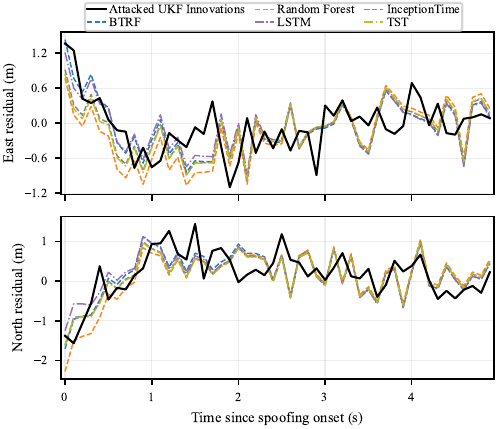}
        \subcaption{Step spoofing}
        \label{fig:step_residual_reconstruction}
    \end{subfigure}

    \vspace{0.6em}

    \begin{subfigure}[t]{0.92\linewidth}
        \centering
        \includegraphics[width=\linewidth]{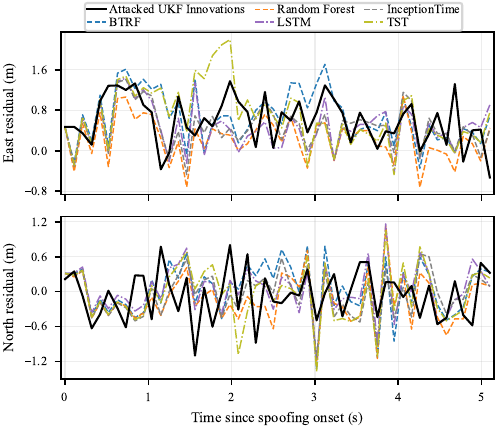}
        \subcaption{Ramp spoofing}
        \label{fig:ramp_residual_reconstruction}
    \end{subfigure}

    \caption{Representative residual-trajectory comparisons for step and ramp spoofing. The observed attacked-UKF innovations are compared with residual trajectories reconstructed using spoofing parameters estimated by BTRF, Random Forest, LSTM, InceptionTime, and TST. Each panel presents the east     and north residual components.}
    \label{fig:representative_residual_reconstruction}
\end{figure}

Fig.~\ref{fig:representative_residual_reconstruction} illustrates the residual-domain behavior of the leading methods in each estimation category, as identified in Table~\ref{tab:iid_held_test_results}. For both spoofing profiles, the reconstructed innovations reproduce portions of the observed temporal patterns, although discrepancies remain in individual fluctuations. Despite differences in parameter-recovery accuracy, the selected methods can produce similar residual trajectories, highlighting the distinction between reproducing observed innovations and accurately recovering the underlying spoofing parameters.

\begin{table*}[t]
\centering
\caption{Spoofing-parameter recovery accuracy on the test set.
D and R denote derived and residual-only inputs, respectively.
For learning-based estimators, results are reported as mean
\(\pm\) standard deviation across three training seeds.}
\label{tab:iid_held_test_results}

\scriptsize
\setlength{\tabcolsep}{2.5pt}
\renewcommand{\arraystretch}{1.05}

\begin{adjustbox}{max width=\textwidth}
\begin{tabular}{@{}l@{\hspace{5pt}}cccc@{\hspace{8pt}}cccc@{}}
\toprule
\multirow{2}{*}{Model / Input} &
\multicolumn{4}{c}{Step parameter recovery} &
\multicolumn{4}{c}{Ramp-rate recovery} \\
\cmidrule(lr){2-5}
\cmidrule(lr){6-9}
& RMSE (m) & nRMSE & MAE (m) & Rel. MAE
& RMSE (m/s) & nRMSE & MAE (m/s) & Rel. MAE \\
\midrule

\multicolumn{9}{@{}l}{\textit{Direct model-based estimation}} \\
\addlinespace[1pt]

PDGN
& $4.261$ & $0.426$ & $2.227$ & $0.376$
& $\mathbf{1.089}$ & $\mathbf{0.436}$ & $\mathbf{0.718}$ & $0.720$ \\

BTRF
& $\mathbf{4.226}$ & $\mathbf{0.423}$ & $\mathbf{2.215}$ & $\mathbf{0.372}$
& $1.093$ & $0.437$ & $0.719$ & $\mathbf{0.708}$ \\

\midrule
\multicolumn{9}{@{}l}{\textit{Fixed-Window Statistical Regression}} \\
\addlinespace[1pt]

Ridge / D
& $4.547 \pm 0.004$ & $0.455 \pm 0.000$ & $3.861 \pm 0.007$ & $0.611 \pm 0.001$
& $1.306 \pm 0.002$ & $0.522 \pm 0.001$ & $1.122 \pm 0.002$ & $0.904 \pm 0.001$ \\

Ridge / R
& $4.835 \pm 0.013$ & $0.484 \pm 0.001$ & $4.153 \pm 0.012$ & $0.643 \pm 0.002$
& $1.366 \pm 0.002$ & $0.547 \pm 0.001$ & $1.185 \pm 0.002$ & $0.932 \pm 0.001$ \\

Random Forest / D
& $\mathbf{3.042 \pm 0.010}$ & $\mathbf{0.304 \pm 0.001}$
& $\mathbf{2.116 \pm 0.006}$ & $\mathbf{0.345 \pm 0.001}$
& $\mathbf{0.777 \pm 0.003}$ & $\mathbf{0.311 \pm 0.001}$
& $\mathbf{0.596 \pm 0.002}$ & $\mathbf{0.531 \pm 0.003}$ \\

Random Forest / R
& $3.411 \pm 0.012$ & $0.341 \pm 0.001$ & $2.459 \pm 0.007$ & $0.398 \pm 0.002$
& $0.974 \pm 0.002$ & $0.390 \pm 0.001$ & $0.799 \pm 0.002$ & $0.649 \pm 0.004$ \\

SVR / D
& $3.989 \pm 0.019$ & $0.399 \pm 0.002$ & $3.027 \pm 0.014$ & $0.502 \pm 0.003$
& $0.943 \pm 0.006$ & $0.377 \pm 0.002$ & $0.762 \pm 0.004$ & $0.689 \pm 0.002$ \\

SVR / R
& $4.036 \pm 0.020$ & $0.404 \pm 0.002$ & $3.005 \pm 0.014$ & $0.504 \pm 0.003$
& $0.987 \pm 0.005$ & $0.395 \pm 0.002$ & $0.780 \pm 0.005$ & $0.709 \pm 0.004$ \\

XGBoost / D
& $3.274 \pm 0.006$ & $0.327 \pm 0.001$ & $2.570 \pm 0.006$ & $0.423 \pm 0.000$
& $0.859 \pm 0.002$ & $0.344 \pm 0.001$ & $0.711 \pm 0.002$ & $0.613 \pm 0.001$ \\

XGBoost / R
& $3.717 \pm 0.006$ & $0.372 \pm 0.001$ & $2.945 \pm 0.007$ & $0.486 \pm 0.002$
& $1.027 \pm 0.002$ & $0.411 \pm 0.001$ & $0.865 \pm 0.003$ & $0.715 \pm 0.002$ \\

\midrule
\multicolumn{9}{@{}l}{\textit{Recursive temporal estimation}} \\
\addlinespace[1pt]

LSTM / D
& $\mathbf{2.702 \pm 0.015}$ & $\mathbf{0.270 \pm 0.002}$
& $\mathbf{1.699 \pm 0.038}$ & $\mathbf{0.285 \pm 0.004}$
& $\mathbf{0.517 \pm 0.008}$ & $\mathbf{0.207 \pm 0.003}$
& $\mathbf{0.379 \pm 0.013}$ & $\mathbf{0.404 \pm 0.008}$ \\

LSTM / R
& $2.826 \pm 0.013$ & $0.283 \pm 0.001$ & $1.788 \pm 0.007$ & $0.299 \pm 0.003$
& $0.559 \pm 0.004$ & $0.224 \pm 0.002$ & $0.410 \pm 0.002$ & $0.428 \pm 0.010$ \\

\midrule
\multicolumn{9}{@{}l}{\textit{Local receptive-field estimation}} \\
\addlinespace[1pt]

TCN / D
& $\mathbf{2.748 \pm 0.005}$ & $\mathbf{0.275 \pm 0.001}$
& $1.862 \pm 0.013$ & $0.318 \pm 0.003$
& $0.554 \pm 0.004$ & $0.222 \pm 0.002$ & $0.433 \pm 0.008$ & $0.453 \pm 0.002$ \\

TCN / R
& $2.877 \pm 0.014$ & $0.288 \pm 0.001$ & $1.944 \pm 0.007$ & $0.329 \pm 0.004$
& $0.597 \pm 0.002$ & $0.239 \pm 0.001$ & $0.467 \pm 0.001$ & $0.484 \pm 0.003$ \\

ResNet / D
& $2.869 \pm 0.032$ & $0.287 \pm 0.003$ & $1.977 \pm 0.013$ & $0.334 \pm 0.003$
& $0.591 \pm 0.011$ & $0.237 \pm 0.004$ & $0.466 \pm 0.016$ & $0.481 \pm 0.018$ \\

ResNet / R
& $3.086 \pm 0.021$ & $0.309 \pm 0.002$ & $2.156 \pm 0.038$ & $0.367 \pm 0.005$
& $0.658 \pm 0.013$ & $0.263 \pm 0.005$ & $0.522 \pm 0.020$ & $0.529 \pm 0.014$ \\

InceptionTime / D
& $2.761 \pm 0.022$ & $0.276 \pm 0.002$
& $\mathbf{1.803 \pm 0.020}$ & $\mathbf{0.301 \pm 0.005}$
& $\mathbf{0.553 \pm 0.012}$ & $\mathbf{0.221 \pm 0.005}$
& $\mathbf{0.423 \pm 0.007}$ & $\mathbf{0.437 \pm 0.010}$ \\

InceptionTime / R
& $2.928 \pm 0.005$ & $0.293 \pm 0.001$ & $1.958 \pm 0.005$ & $0.332 \pm 0.001$
& $0.601 \pm 0.008$ & $0.240 \pm 0.003$ & $0.459 \pm 0.005$ & $0.483 \pm 0.007$ \\

\midrule
\multicolumn{9}{@{}l}{\textit{Global-dependency estimation}} \\
\addlinespace[1pt]

TST / D
& $\mathbf{2.862 \pm 0.008}$ & $\mathbf{0.286 \pm 0.001}$
& $\mathbf{1.955 \pm 0.005}$ & $\mathbf{0.338 \pm 0.002}$
& $\mathbf{0.581 \pm 0.006}$ & $\mathbf{0.233 \pm 0.003}$
& $\mathbf{0.460 \pm 0.005}$ & $\mathbf{0.486 \pm 0.003}$ \\

TST / R
& $3.053 \pm 0.009$ & $0.305 \pm 0.001$ & $2.139 \pm 0.019$ & $0.371 \pm 0.004$
& $0.649 \pm 0.004$ & $0.260 \pm 0.002$ & $0.515 \pm 0.007$ & $0.532 \pm 0.002$ \\

PatchTST / D
& $4.604 \pm 0.206$ & $0.460 \pm 0.021$ & $3.881 \pm 0.191$ & $0.623 \pm 0.031$
& $1.358 \pm 0.085$ & $0.543 \pm 0.034$ & $1.181 \pm 0.080$ & $0.930 \pm 0.055$ \\

PatchTST / R
& $4.562 \pm 0.025$ & $0.456 \pm 0.003$ & $3.787 \pm 0.023$ & $0.611 \pm 0.007$
& $1.282 \pm 0.002$ & $0.513 \pm 0.001$ & $1.112 \pm 0.004$ & $0.889 \pm 0.007$ \\

\bottomrule
\end{tabular}
\end{adjustbox}
\end{table*}

\subsection{Estimator-Feedback Ablation}
\label{subsec:estimator_feedback_ablation}

To assess whether spoofing-parameter recovery depends on estimator-induced residual mapping in~\eqref{eq:forward_operator}, we compare the original full-feedback UKF residual sequence with modified residual constructions that either remove post-onset GNSS measurement feedback or scale the post-onset UKF correction. The first variant is a dead-reckoning (DR) baseline for GNSS-degraded navigation~\cite{Javed2026GPSDeniedMapMatching}. Let $\{\hat{\mathbf{s}}_k^{\mathrm{DR}}\}_{k\ge k_{\mathrm{on}}}$ denote the dead-reckoning state sequence initialized from the estimator state immediately before spoof onset and propagated according to~\eqref{eq:process} without post-onset GNSS measurement updates. The DR residual is then computed using the residual definition in~\eqref{eq:residual},
\begin{equation}
\boldsymbol{\nu}_k^{\mathrm{DR}} = \mathbf{z}_k - h_{\mathrm{meas}}(\hat{\mathbf{s}}_k^{\mathrm{DR}}), \qquad k\ge k_{\mathrm{on}}.
\label{eq:dr_residual}
\end{equation}
This removes the Kalman gain and covariance recursion from post-onset residual generation. 

The feedback-scaled UKF variant retains the UKF rollout but scales the post-onset measurement correction in~\eqref{eq:update}:
\begin{equation}
\hat{\mathbf{s}}_{k|k}^{(\gamma)} = \hat{\mathbf{s}}_{k|k-1}^{(\gamma)} + \gamma \mathbf{K}_k^{(\gamma)}\boldsymbol{\nu}_k^{(\gamma)},
\qquad k\ge k_{\mathrm{on}},
\label{eq:feedback_ablation_update}
\end{equation}
where \(\gamma\in\{0,0.5,1\}\) is the feedback-retention factor. Here, \(\gamma=1\) is the original full-feedback UKF reference, \(\gamma=0.5\) partially retains the post-onset measurement correction, and \(\gamma=0\) suppresses it while retaining UKF prediction.

Table~\ref{tab:feedback_ablation} compares recovery from dead-reckoning residuals, feedback-scaled UKF, and the original full-feedback UKF residuals on the same test cases.
\begin{table*}[t]
\centering
\caption{Estimator-feedback comparison for residual-based spoofing-parameter recovery on the test set. Dead reckoning forms residuals from open-loop kinematic prediction without post-onset GNSS measurement updates; \(\gamma\) is the feedback-retention factor for the UKF residual sequence. Results are reported as mean \(\pm\) standard deviation across three training seeds.}
\label{tab:feedback_ablation}

\scriptsize
\setlength{\tabcolsep}{3.2pt}
\renewcommand{\arraystretch}{1.05}

\begin{tabular*}{\textwidth}{@{\extracolsep{\fill}}lccccccc@{}}
\toprule

\multirow{2}{*}{Model} & \multirow{2}{*}{Residual generation} & \multicolumn{3}{c}{Step parameter recovery}
& \multicolumn{3}{c}{Ramp-rate recovery} \\

\cmidrule(lr){3-5}
\cmidrule(lr){6-8}

& & RMSE (m) & MAE (m) & Rel. MAE & RMSE (m/s) & MAE (m/s) & Rel. MAE \\

\midrule

\multicolumn{8}{l}{\textit{Fixed-window statistical regression}} \\
\addlinespace[1pt]

Ridge
& Dead reckoning
& $5.295 \pm 0.006$
& $4.568 \pm 0.004$
& $0.702 \pm 0.001$
& $1.438 \pm 0.001$
& $1.259 \pm 0.001$
& $0.985 \pm 0.000$ \\

Ridge
& UKF, \(\gamma=0.0\)
& $6.735 \pm 0.012$
& $6.116 \pm 0.009$
& $0.875 \pm 0.001$
& $1.578 \pm 0.002$
& $1.397 \pm 0.001$
& $0.985 \pm 0.001$ \\

Ridge
& UKF, \(\gamma=0.5\)
& $6.074 \pm 0.008$
& $5.471 \pm 0.007$
& $0.785 \pm 0.001$
& $1.570 \pm 0.000$
& $1.391 \pm 0.000$
& $0.987 \pm 0.001$ \\

Ridge
& UKF, \(\gamma=1.0\)
& $\mathbf{4.835 \pm 0.013}$
& $\mathbf{4.153 \pm 0.012}$
& $\mathbf{0.643 \pm 0.002}$
& $\mathbf{1.366 \pm 0.002}$
& $\mathbf{1.185 \pm 0.002}$
& $\mathbf{0.932 \pm 0.001}$ \\

\midrule

\multicolumn{8}{l}{\textit{Recursive temporal estimation}} \\
\addlinespace[1pt]

LSTM
& Dead reckoning
& $3.415 \pm 0.045$
& $2.378 \pm 0.050$
& $0.408 \pm 0.010$
& $0.652 \pm 0.008$
& $0.493 \pm 0.008$
& $0.477 \pm 0.011$ \\

LSTM
& UKF, \(\gamma=0.0\)
& $6.845 \pm 0.004$
& $6.122 \pm 0.006$
& $0.889 \pm 0.001$
& $1.471 \pm 0.001$
& $1.289 \pm 0.001$
& $0.976 \pm 0.006$ \\

LSTM
& UKF, \(\gamma=0.5\)
& $6.849 \pm 0.008$
& $6.118 \pm 0.009$
& $0.889 \pm 0.001$
& $1.466 \pm 0.002$
& $1.286 \pm 0.001$
& $0.980 \pm 0.004$ \\

LSTM
& UKF, \(\gamma=1.0\)
& $\mathbf{2.826 \pm 0.013}$
& $\mathbf{1.788 \pm 0.007}$
& $\mathbf{0.299 \pm 0.003}$
& $\mathbf{0.559 \pm 0.004}$
& $\mathbf{0.410 \pm 0.002}$
& $\mathbf{0.428 \pm 0.010}$ \\

\bottomrule
\end{tabular*}
\end{table*}
These comparisons show that recoverability is not explained by direct measurement mismatch alone. Dead reckoning remains recoverable, but the original full-feedback UKF residual sequence gives the lowest errors for both Ridge regression and LSTM, indicating that recursive estimator feedback adds useful temporal structure rather than merely filtering the attack signature. Suppressing or weakening the post-onset correction produces larger errors than both dead reckoning and the full-feedback UKF reference, especially for LSTM. Thus, simply running the UKF open loop after spoof onset does not preserve the same recoverable temporal structure as the original recursive estimator. This supports the estimator-induced residual mapping in~\eqref{eq:forward_operator}, which underlies the inverse formulation in~\eqref{eq:inverse_problem}.

\subsection{Inference-Time Complexity}

Table~\ref{tab:iid_timing_results} shows that direct model-based inference operates in the second-scale regime, whereas all learning-based methods achieve millisecond-scale inference. This difference arises because direct inference repeatedly evaluates the nonlinear estimator-induced forward model during iterative optimization, whereas learning-based approaches recover spoofing-process parameters through a single forward evaluation after offline training. The resulting computational gap reflects the trade-off between explicit numerical inversion of the estimator-induced forward model and  learned approximation of the corresponding inverse mapping.

\begin{table}[t]
\centering
\caption{Inference latency of the evaluated inverse-estimation methods on the test set. All learning-based estimators use derived features. Latencies are reported as mean $\pm$ standard deviation (ms/trajectory).}
\label{tab:iid_timing_results}

\scriptsize
\setlength{\tabcolsep}{5pt}
\renewcommand{\arraystretch}{1.05}

\begin{tabular}{lc}
\toprule
Model / Input & Latency (ms/trajectory) \\
\midrule

\multicolumn{2}{l}{\textit{Direct model-based estimation}} \\
PDGN            & $6,608.715 \pm 6,033.596$ \\
BTRF            & $3,176.410 \pm 940.976$ \\

\midrule
\multicolumn{2}{l}{\textit{Fixed-window statistical regression}} \\
Ridge           & $\mathbf{0.024 \pm 0.001}$ \\
Random Forest   & $6.593 \pm 0.065$ \\
SVR             & $13.671 \pm 0.170$ \\
XGBoost         & $0.638 \pm 0.006$ \\

\midrule
\multicolumn{2}{l}{\textit{Recursive temporal estimation}} \\
LSTM            & $2.806 \pm 0.072$ \\

\midrule
\multicolumn{2}{l}{\textit{Local receptive-field estimation}} \\
TCN             & $3.491 \pm 0.248$ \\
ResNet          & $0.889 \pm 0.011$ \\
InceptionTime   & $1.694 \pm 0.072$ \\

\midrule
\multicolumn{2}{l}{\textit{Global-dependency estimation}} \\
TST             & $1.628 \pm 0.032$ \\
PatchTST        & $6.827 \pm 0.131$ \\

\bottomrule
\end{tabular}
\end{table}

\subsection{Recoverability Under Parameter Proximity}

\begin{figure}[tbh]
    \centering
    \includegraphics[width=\columnwidth]{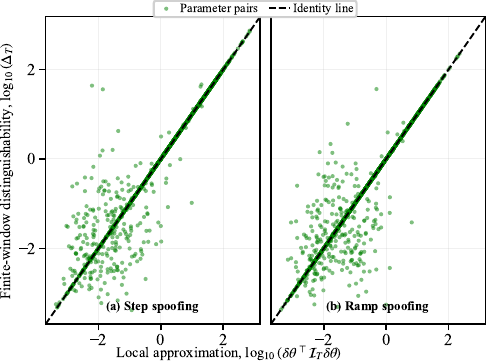}
    \caption{Local recoverability approximation for step and ramp spoofing profiles. The exact finite-window distinguishability $\Delta_T$ is compared with the local quadratic approximation $\delta\boldsymbol{\theta}^\top\bm{\mathcal I}_T\delta\boldsymbol{\theta}$. Points close to the dashed identity line indicate agreement between the exact and local distinguishability measures.}
    \label{fig:local_approximation_validation}
\end{figure}

The proposed local recoverability characterization accurately approximates the exact finite-window distinguishability between nearby spoofing parameters. The local quadratic approximation closely matches the exact finite-window distinguishability for both step and ramp spoofing profiles (Fig.~\ref{fig:local_approximation_validation}), with Pearson correlations exceeding $0.95$ and coefficients of determination above $0.91$ (Table~\ref{tab:local_approximation_validation}). Although larger discrepancies occur for parameter pairs with very small distinguishability, consistent with the higher-order remainder in \eqref{eq:local_distinguishability_expansion}, the high rank correlations indicate that the approximation preserves the relative ordering of local recoverability. These results provide empirical support for $\bm{\mathcal I}_T$ as a reliable local measure of finite-window inverse-problem conditioning.

\begin{figure}[tbh]
\centering
\begin{subfigure}[t]{0.92\linewidth}
    \centering
    \includegraphics[width=\linewidth]{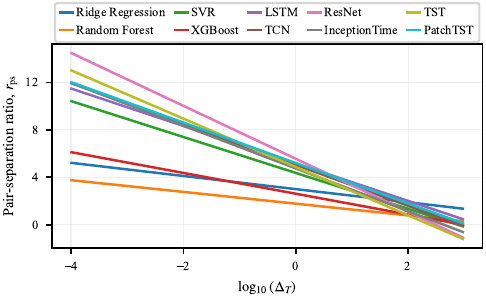}
    \subcaption{Step spoofing}
    \label{fig:pair_collapse_step}
\end{subfigure}

\vspace{0.6em}

\begin{subfigure}[t]{0.92\linewidth}
    \centering
    \includegraphics[width=\linewidth]{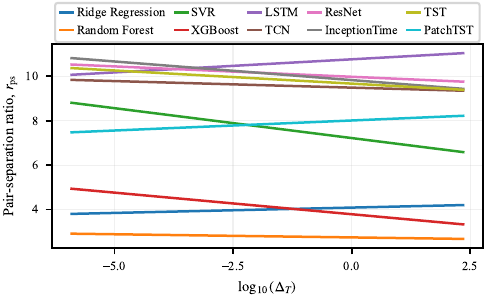}
    \subcaption{Ramp spoofing}
    \label{fig:pair_collapse_ramp}
\end{subfigure}

\caption{Pair-separation ratio $r_{\mathrm{ps}}$ as a function of finite-window distinguishability, $\log_{10}(\Delta_T)$ for each inverse estimator. Values of $r_{\mathrm{ps}}$ approaching unity indicate improved preservation of the true pairwise parameter separation after reconstruction.}
\label{fig:deltaT_pair_separation}
\end{figure}

The influence of finite-window distinguishability on spoofing-parameter recovery depends strongly on the spoofing dynamics. For step spoofing (Fig.~\ref{fig:pair_collapse_step}), increasing distinguishability drives the pair-separation ratio toward unity across all evaluated inverse estimators, indicating progressively improved preservation of the true local parameter geometry. As distinguishability increases, the pair-separation ratios also converge across estimator families, suggesting that stronger residual-trajectory separation reduces the dependence of local parameter-geometry preservation on the inverse-estimation architecture. In contrast, the pair-separation ratios remain strongly estimator dependent over a substantially wider distinguishability range for ramp spoofing (Fig.~\ref{fig:pair_collapse_ramp}), indicating that continuously evolving spoofing dynamics remain intrinsically more difficult to recover from finite observation windows.

\begin{table}[tbh]
\centering
\caption{Quantitative validation of the local recoverability approximation using 1800 parameter pairs per spoofing profile. Pearson and Spearman correlation coefficients, regression slope, and $R^2$ quantify the linear agreement, rank consistency, scaling, and goodness of fit between the exact finite-window distinguishability $\Delta_T$ and its local quadratic approximation $\delta\boldsymbol{\theta}^\top\bm{\mathcal I}_T\delta\boldsymbol{\theta}$. Error statistics summarize the absolute logarithmic approximation error $|e_{\log}|=|\log_{10}(\Delta_T)-\log_{10}(\delta\boldsymbol{\theta}^\top\bm{\mathcal I}_T\delta\boldsymbol{\theta})|$.}
\label{tab:local_approximation_validation}
\scriptsize
\setlength{\tabcolsep}{3.6pt}
\begin{tabular}{lccccccc}
\toprule
\multirow{2}{*}{\shortstack{Spoofing\\Profile}} & \multicolumn{2}{c}{Correlation} & \multirow{2}{*}{Slope} & \multirow{2}{*}{$R^2$} & \multicolumn{3}{c}{Error $|e_{\log}|$} \\
\cmidrule(lr){2-3}\cmidrule(lr){6-8}
& Pearson $r$ & Spearman $\rho$ & & & Median & Mean & 95th pct. \\
\midrule
Step & 0.964 & 0.982 & 0.966 & 0.930 & 0.000 & 0.105 & 0.835 \\
Ramp & 0.954 & 0.956 & 0.967 & 0.910 & 0.000 & 0.111 & 0.928 \\
\bottomrule
\end{tabular}
\end{table}

\subsection{Measurement-Noise Sensitivity}

\begin{figure}[t]
\centering

\begin{subfigure}[t]{0.92\linewidth}
    \centering
    \includegraphics[width=\linewidth]{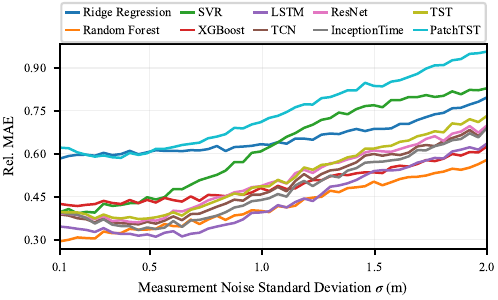}
    \caption{Step spoofing}
    \label{fig:noise_sensitivity_step}
\end{subfigure}

\vspace{0.6em}

\begin{subfigure}[t]{0.92\linewidth}
    \centering
    \includegraphics[width=\linewidth]{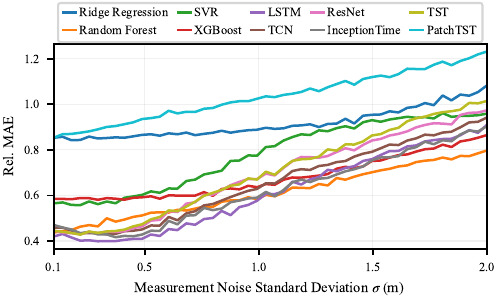}
    \caption{Ramp spoofing}
    \label{fig:noise_sensitivity_ramp}
\end{subfigure}

\caption{Measurement-noise sensitivity of spoofing-parameter recovery for the derived representation. Rel. MAE is shown as a function of measurement-noise standard deviation.}
\label{fig:noise_sensitivity}
\end{figure}

Increasing measurement uncertainty degrades spoofing-parameter recovery across all evaluated learning-based inverse estimators (Fig.~\ref{fig:noise_sensitivity}), although the sensitivity to measurement uncertainty is strongly architecture dependent. Different degradation rates across estimator families indicate that competing inference architectures exploit the available recoverable information with varying degrees of robustness to observation uncertainty.

This architecture-dependent sensitivity is observed for both step (Fig.~\ref{fig:noise_sensitivity_step}) and ramp spoofing (Fig.~\ref{fig:noise_sensitivity_ramp}), although the magnitude of degradation differs between the two spoofing modalities. These differences indicate that recoverability depends not only on measurement quality but also on the temporal evolution of the spoofing process encoded in the residual trajectory. Despite increasing measurement uncertainty, the relative ordering of the evaluated estimator families remains largely unchanged across the considered noise range, indicating that observation noise reduces the amount of recoverable information without fundamentally altering the comparative effectiveness of the competing learning-based inference architectures.

\subsection{Effect of Temporal Misalignment on Recoverability}

\begin{figure}[tbh]
\centering

\begin{subfigure}[t]{0.92\linewidth}
    \centering
    \includegraphics[width=\linewidth]
    {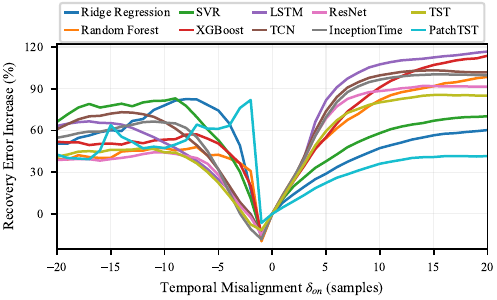}
    \caption{Step spoofing}
    \label{fig:temporal_step}
\end{subfigure}

\vspace{0.6em}

\begin{subfigure}[t]{0.92\linewidth}
    \centering
    \includegraphics[width=\linewidth]
    {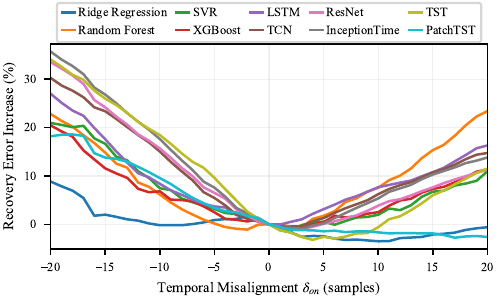}
    \caption{Ramp spoofing}
    \label{fig:temporal_ramp}
\end{subfigure}

\caption{Temporal-misalignment sensitivity of spoofing-parameter recovery for the derived representation. Recovery degradation is reported as the percentage increase in parameter-recovery RMSE relative to the onset-aligned condition $(\delta_{on}=0)$. Negative offsets include increasing portions of nominal pre-spoof residual dynamics, whereas positive offsets progressively exclude the initial spoof-induced residual transient from the observation window.}
\label{fig:temporal_misalignment}
\end{figure}

Recoverability exhibits different sensitivity to temporal misalignment for step and ramp spoofing processes (Fig.~\ref{fig:temporal_misalignment}). Step-spoofing recovery degrades rapidly as the observation window moves away from the onset-aligned condition (Fig.~\ref{fig:temporal_step}), whereas ramp-spoofing recovery remains comparatively robust over the same range of temporal offsets (Fig.~\ref{fig:temporal_ramp}). These contrasting behaviors indicate that temporal recoverability depends strongly on how spoof-induced information is distributed within the residual trajectory.

Step-spoofing recovery additionally exhibits a pronounced asymmetry with respect to the temporal offset. Positive offsets consistently produce larger degradation than negative offsets of comparable magnitude across most estimators. This asymmetry indicates that a substantial fraction of the information required for step-parameter recovery is concentrated within the residual transient immediately following spoof onset. Shifting the observation window beyond the onset progressively excludes this informative transient, whereas negative offsets primarily introduce additional nominal residual dynamics while preserving the spoof-induced transient.

In contrast, ramp-spoofing recovery remains approximately symmetric about the onset-aligned condition. Because ramp-induced residual information is distributed more uniformly throughout the observation window, moderate temporal shifts remove only a limited fraction of the information required for parameter recovery. These results indicate that temporal recoverability is governed not only by observation-window alignment but also by the temporal distribution of spoof-induced information within the residual trajectory.

\section{Conclusion}
\label{sec:conclusion}

This paper formulated GNSS spoofing-parameter recovery as an estimator-induced inverse problem, where recursive estimator dynamics map spoofing-process parameters to finite residual trajectories. A finite-window recoverability analysis examined global residual-trajectory distinguishability and established Jacobian-based sufficient conditions for local identifiability, with the smallest eigenvalue of the information matrix quantifying local recovery conditioning.

KITTI-based experiments demonstrated the recovery of step-bias and ramp-rate spoofing parameters through both direct model-based optimization and supervised inverse estimation. Sequence-learning methods generally achieved lower recovery errors than fixed-window statistical regressors, while derived residual representations further improved recovery for most learning-based methods, highlighting the importance of temporal modeling and feature representation in inverse estimation. The dead-reckoning and estimator-feedback ablation showed that parameter recovery is not explained by direct measurement mismatch alone. Although recovery remained possible without full recursive feedback, the original full-feedback UKF yielded the lowest errors among the evaluated configurations, indicating that the estimator's recursive response contributes useful temporal structure for spoofing-parameter inference. Controlled studies further showed that increasing measurement uncertainty degraded parameter estimation, while the effects of temporal misalignment depended on the spoofing profile and the portion of the residual trajectory retained in the observation window.

More broadly, these results suggest that recursive estimator residuals should be viewed not merely as indicators of abnormality but as structured signals from which latent spoofing-process properties can be inferred. Future work will extend the formulation beyond the step and ramp profiles considered here to more general time-varying spoofing processes, while relaxing assumptions regarding known spoofing onset and attack structure, and examine adaptive observation-window selection based on finite-window recoverability characteristics.

\bibliographystyle{IEEEtran}
\bibliography{ref}

@inproceedings{OwusuAmbrose2026OnsetLocalization,
  author    = {Owusu-Ambrose, Frederick and
               others},
  title     = {Onset Localization Under Deceptive {GNSS} in Nonlinear State Estimators},
  booktitle = {2026 IEEE International Conference on Systems, Man, and Cybernetics (SMC)},
  year      = {2026},
  publisher = {IEEE}
}

@article{Badue2021SelfDriving,
  author = {Badue, Claudine and others},
  title = {Self-driving cars: A survey},
  journal = {Expert Systems with Applications},
  volume = {165},
  pages = {113816},
  year = {2021},
  doi = {10.1016/j.eswa.2020.113816}}

@inproceedings{Humphreys2008Assessing,
  title={Assessing the spoofing threat: Development of a portable {GPS} civilian spoofer},
  author={Humphreys, Todd E. and others},
  booktitle={Proceedings of the 21st International Technical Meeting of the Satellite Division of The Institute of Navigation (ION GNSS 2008)},
  pages={2314--2325},
  year={2008}}

@inproceedings{Tippenhauer2011Requirements,
  title={On the requirements for successful {GPS} spoofing attacks},
  author={Tippenhauer, Nils Ole and P{\"o}pper, Christina and Rasmussen, Kasper Bonne and {\v{C}}apkun, Srdjan},
  booktitle={Proceedings of the 18th ACM Conference on Computer and Communications Security (CCS)},
  pages={75--86},
  year={2011}}

@article{Psiaki2016SpoofingSurvey,
  author = {Psiaki, Mark L. and Humphreys, Todd E.},
  title = {GNSS Spoofing and Detection},
  journal = {Proceedings of the IEEE},
  volume = {104},
  number = {6},
  pages = {1258--1270},
  year = {2016},
  doi = {10.1109/JPROC.2016.2526658}}

@article{geiger2013vision,
  title={Vision meets robotics: The kitti dataset},
  author={Geiger, Andreas and Lenz, Philip and Stiller, Christoph and Urtasun, Raquel},
  journal={The international journal of robotics research},
  volume={32},
  number={11},
  pages={1231--1237},
  year={2013},
  publisher={Sage Publications Sage UK: London, England}}

@INPROCEEDINGS{kong2015kinematic, author={Kong, Jason and Pfeiffer, Mark and Schildbach, Georg and Borrelli, Francesco}, 
booktitle={2015 IEEE Intelligent Vehicles Symposium (IV)},
title={Kinematic and dynamic vehicle models for autonomous driving control design}, year={2015}, volume={}, number={}, 
pages={1094-1099}, doi={10.1109/IVS.2015.7225830}}

@article{Wang2025SensorFusionReview,
  author={Wang, Shoude and Ahmad, Nur Syazreen},
  title={A Comprehensive Review on Sensor Fusion Techniques for Localization of a Dynamic Target in GPS-Denied Environments},
  journal={IEEE Access},
  year={2025},
  volume={13},
  pages={2252--2285},
  doi={10.1109/ACCESS.2024.3519874}}

@article{He2023GNSSINSSurvey,
  author={He, Yuan and Li, Jichuan and Liu, Junjie},
  title={Research on GNSS INS \& GNSS/INS Integrated Navigation Method for Autonomous Vehicles: A Survey},
  journal={IEEE Access},
  volume={11},
  pages={79033--79055},
  year={2023},
  doi={10.1109/ACCESS.2023.3299290}}

@article{Jarraya2025GNSSDeniedReview,
  author={Jarraya, Imen and Al-Batati, Abdulrahman and Kadri, Muhammad Bilal and Abdelkader, Mohamed and Ammar, Adel and Boulila, Wadii and Koubaa, Anis},
  title={Gnss-denied unmanned aerial vehicle navigation: analyzing computational complexity, sensor fusion, and localization methodologies},
  journal={Satellite Navigation},
  volume={6},
  number={9},
  year={2025},
  doi={10.1186/s43020-025-00162-z}}

@article{gao2024robust,
  title={A robust and fast GNSS-inertial-LiDAR odometry with INS-centric multiple modalities by IESKF},
  author={Gao, Jixin and Sha, Jianjun and Li, Hongwen and Wang, Yanheng},
  journal={IEEE Transactions on Instrumentation and Measurement},
  volume={73},
  pages={1--12},
  year={2024},
  publisher={IEEE}}

@article{Ghanizadegan2025QNUKF,
  title={Quaternion-based unscented Kalman filter for 6-DoF vision-based inertial navigation in GPS-denied regions},
  author={Ghanizadegan, Khashayar and Hashim, Hashim A},
  journal={IEEE Transactions on Instrumentation and Measurement},
  volume={74},
  pages={1--13},
  year={2024},
  publisher={IEEE}}

@article{Yusefi2024GDVIO,
  title={A generalizable D-VIO and its fusion with GNSS/IMU for improved autonomous vehicle localization},
  author={Yusefi, Abdullah and others},
  journal={IEEE Transactions on Intelligent Vehicles},
  volume={9},
  number={1},
  pages={2893--2907},
  year={2023},
  publisher={IEEE}}

@inproceedings{Cao2023CSLAM,
  title={Cooperative lidar localization and mapping for v2x connected autonomous vehicles},
  author={Cao, Bingyi and Ritter, Claas-Norman and Alomari, Khaled and Goehring, Daniel},
  booktitle={2023 IEEE/RSJ International Conference on Intelligent Robots and Systems (IROS)},
  pages={11019--11026},
  year={2023},
  organization={IEEE}}

@article{Barbieri2024CooperativeLiDAR,
  title={Deep learning-based cooperative LiDAR sensing for improved vehicle positioning},
  author={Barbieri, Luca and Tedeschini, Bernardo Camajori and Brambilla, Mattia and Nicoli, Monica},
  journal={IEEE Transactions on Signal Processing},
  volume={72},
  pages={1666--1682},
  year={2024},
  publisher={IEEE}}

@Article{Liu2018SpoofingImpact,
AUTHOR = {Liu, Yang and Li, Sihai and Fu, Qiangwen and Liu, Zhenbo},
TITLE = {Impact Assessment of GNSS Spoofing Attacks on INS/GNSS Integrated Navigation System},
JOURNAL = {Sensors},
VOLUME = {18},
YEAR = {2018},
NUMBER = {5},
ARTICLE-NUMBER = {1433},
PubMedID = {29734715},
ISSN = {1424-8220},
DOI = {10.3390/s18051433}
}

@article{Bai2018TCN,
  title={An empirical evaluation of generic convolutional and recurrent networks for sequence modeling},
  author={Bai, Shaojie and Kolter, J Zico and Koltun, Vladlen},
  journal={arXiv preprint arXiv:1803.01271},
  year={2018}}

@article{Nie2023PatchTST,
  title={A time series is worth 64 words: Long-term forecasting with transformers. arXiv 2022},
  author={Nie, Yuqi and Nguyen, Nam H and Sinthong, Phanwadee and Kalagnanam, Jayant},
  journal={arXiv preprint arXiv:2211.14730},
  year={2022}}

@inproceedings{Wang2017ResNet,
  title={Time series classification from scratch with deep neural networks: A strong baseline},
  author={Wang, Zhiguang and Yan, Weizhong and Oates, Tim},
  booktitle={2017 International joint conference on neural networks (IJCNN)},
  pages={1578--1585},
  year={2017},
  organization={IEEE}}

@article{Fawaz2020InceptionTime,
  title={Inceptiontime: Finding alexnet for time series classification},
  author={Ismail Fawaz, Hassan and Lucas, Benjamin and Forestier, Germain and Pelletier, Charlotte and Schmidt, Daniel F and Weber, Jonathan and Webb, Geoffrey I and Idoumghar, Lhassane and Muller, Pierre-Alain and Petitjean, Fran{\c{c}}ois},
  journal={Data mining and knowledge discovery},
  volume={34},
  number={6},
  pages={1936--1962},
  year={2020},
  publisher={Springer}}

@article{hoerl1970ridge,
  title={Ridge regression: Biased estimation for nonorthogonal problems},
  author={Hoerl, Arthur E and Kennard, Robert W},
  journal={Technometrics},
  volume={12},
  number={1},
  pages={55--67},
  year={1970},
  publisher={Taylor \& Francis}}

@article{smola2004tutorial,
  title={A tutorial on support vector regression},
  author={Smola, Alex J and Sch{\"o}lkopf, Bernhard},
  journal={Statistics and computing},
  volume={14},
  number={3},
  pages={199--222},
  year={2004},
  publisher={Springer}}

@article{breiman2001random,
  title={Random forests},
  author={Breiman, Leo},
  journal={Machine learning},
  volume={45},
  number={1},
  pages={5--32},
  year={2001},
  publisher={Springer}}

@inproceedings{chen2016xgboost,
  title={Xgboost: A scalable tree boosting system},
  author={Chen, Tianqi and Guestrin, Carlos},
  booktitle={Proceedings of the 22nd acm sigkdd international conference on knowledge discovery and data mining},
  pages={785--794},
  year={2016}}

@article{armijo1966minimization, title={Minimization of functions having Lipschitz continuous first partial derivatives}, author={Armijo, Larry}, journal={Pacific Journal of mathematics}, volume={16}, number={1}, pages={1--3}, year={1966}, publisher={Mathematical Sciences Publishers}}

@book{nocedal2006numerical, title={Numerical optimization}, author={Nocedal, Jorge and Wright, Stephen J}, year={2006}, publisher={Springer}}

@inproceedings{more2006levenberg, title={The Levenberg-Marquardt algorithm: implementation and theory}, author={Mor{\'e}, Jorge J}, booktitle={Numerical analysis: proceedings of the biennial Conference held at Dundee, June 28--July 1, 1977}, pages={105--116}, year={2006}, organization={Springer}}

@article{rinnooy1987stochastic, title={Stochastic global optimization methods part I: Clustering methods}, author={Rinnooy Kan, AHG and Timmer, Gerrit T}, journal={Mathematical programming}, volume={39}, number={1}, pages={27--56}, year={1987}, publisher={Springer}}

@inproceedings{Zerveas2021TransformerTimeSeries,
  author = {Zerveas, George and Jayaraman, Shyam and Patel, Dhruv and
            Bhamidipaty, Anurag and Eickhoff, Carsten},
  title = {A Transformer-Based Framework for Multivariate Time Series Representation Learning},
  booktitle = {Proceedings of the 27th ACM SIGKDD Conference on Knowledge Discovery and Data Mining},
  pages = {2114--2124},
  year = {2021},
  doi = {10.1145/3447548.3467401}
}

@book{BarShalom2001Estimation,
  author = {Bar-Shalom, Yaakov and Li, X. Rong and Kirubarajan, Thiagalingam},
  title = {Estimation with Applications to Tracking and Navigation},
  publisher = {John Wiley \& Sons},
  year = {2001}
}

@book{Anderson1979OptimalFiltering,
  author = {Anderson, Brian D. O. and Moore, John B.},
  title = {Optimal Filtering},
  publisher = {Prentice Hall},
  year = {1979}
}

@article{Kalman1960Filtering,
  author = {Kalman, Rudolf E.},
  title = {A New Approach to Linear Filtering and Prediction Problems},
  journal = {Journal of Basic Engineering},
  volume = {82},
  number = {1},
  pages = {35--45},
  year = {1960},
  doi = {10.1115/1.3662552}
}

@article{julier2004unscented,
  author={Julier, Simon J. and Uhlmann, Jeffrey K.},
  title={Unscented filtering and nonlinear estimation},
  journal={Proceedings of the IEEE},
  volume={92},
  number={3},
  pages={401--422},
  year={2004},
  doi={10.1109/JPROC.2003.823141}
}

@inproceedings{julier2002scaled,
  author={Julier, Simon J.},
  title={The scaled unscented transformation},
  booktitle={Proceedings of the American Control Conference},
  volume={6},
  pages={4555--4559},
  year={2002},
  doi={10.1109/ACC.2002.1025369}
}

@inproceedings{Julier1997Unscented,
  author = {Julier, Simon J. and Uhlmann, Jeffrey K.},
  title = {A New Extension of the Kalman Filter to Nonlinear Systems},
  booktitle = {Proceedings of SPIE: Signal Processing, Sensor Fusion, and Target Recognition VI},
  volume = {3068},
  pages = {182--193},
  year = {1997},
  doi = {10.1117/12.280797}
}

@article{Hochreiter1997LSTM,
  title={Long Short-Term Memory},
  author={Hochreiter, Sepp and Schmidhuber, Jürgen},
  journal={Neural Computation},
  volume={9},
  number={8},
  pages={1735--1780},
  year={1997},
  publisher={MIT Press}
}

@inproceedings{Vaswani2017Attention,
  title={Attention Is All You Need},
  author={Vaswani, Ashish and Shazeer, Noam and Parmar, Niki and Uszkoreit, Jakob and Jones, Llion and Gomez, Aidan N. and Kaiser, {\L}ukasz and Polosukhin, Illia},
  booktitle={Advances in Neural Information Processing Systems (NeurIPS)},
  volume={30},
  year={2017}
}

@article{BorhaniDarian2022Review,
  author = {Borhani-Darian, Pejman and Broumandan, Ali and Lachapelle, Gerard},
  title = {A Review of GNSS Spoofing Detection and Mitigation Techniques},
  journal = {Sensors},
  volume = {22},
  number = {7},
  pages = {2496},
  year = {2022},
  doi = {10.3390/s22072496}
}

@article{Suo2022LocationCyberCAV,
  author  = {Dajiang Suo and John Moore and Mathew Boesch and Kyle Post and Sanjay E. Sarma},
  title   = {Location-Based Schemes for Mitigating Cyber Threats on Connected and Automated Vehicles: A Survey and Design Framework},
  journal = {IEEE Transactions on Intelligent Transportation Systems},
  year    = {2022},
  volume  = {23},
  number  = {4},
  pages   = {2919--2937},
  doi     = {10.1109/TITS.2020.3038755}
}

@article{Dasgupta2022SensorFusionGNSS,
  author  = {Sagar Dasgupta and Mizanur Rahman and Mhafuzul Islam and Mashrur Chowdhury},
  title   = {A Sensor Fusion-Based {GNSS} Spoofing Attack Detection Framework for Autonomous Vehicles},
  journal = {IEEE Transactions on Intelligent Transportation Systems},
  year    = {2022},
  volume  = {23},
  number  = {12},
  pages   = {23559--23572},
  doi     = {10.1109/TITS.2022.3197817}
}

@article{Yang2023GPSSpoofingLFD,
  author  = {Zhen Yang and others},
  title   = {Anomaly Detection Against {GPS} Spoofing Attacks on Connected and Autonomous Vehicles Using Learning From Demonstration},
  journal = {IEEE Transactions on Intelligent Transportation Systems},
  year    = {2023},
  volume  = {24},
  number  = {9},
  pages   = {9462--9475},
  doi     = {10.1109/TITS.2023.3269029}
}

@article{Wang2023InfrastructureGPS,
  author  = {Feilong Wang and Yuan Hong and Xuegang Ban},
  title   = {Infrastructure-Enabled {GPS} Spoofing Detection and Correction},
  journal = {IEEE Transactions on Intelligent Transportation Systems},
  year    = {2023},
  volume  = {24},
  number  = {12},
  pages   = {13878--13892},
  doi     = {10.1109/TITS.2023.3298785}
}

@article{Bijjahalli2021HighIntegrityAV,
  author  = {Suraj Bijjahalli and Roberto Sabatini},
  title   = {A High-Integrity and Low-Cost Navigation System for Autonomous Vehicles},
  journal = {IEEE Transactions on Intelligent Transportation Systems},
  year    = {2021},
  volume  = {22},
  number  = {1},
  pages   = {356--369},
  doi     = {10.1109/TITS.2019.2957876}
}

@article{Ju2022SceneAwareOdometry,
  author  = {Xiaoliang Ju and Donghao Xu and Huijing Zhao},
  title   = {Scene-Aware Error Modeling of {LiDAR}/Visual Odometry for Fusion-Based Vehicle Localization},
  journal = {IEEE Transactions on Intelligent Transportation Systems},
  year    = {2022},
  volume  = {23},
  number  = {7},
  pages   = {6480--6494},
  doi     = {10.1109/TITS.2021.3058054}
}

@article{Jo2012IMMVehiclePositioning,
  author  = {Kichun Jo and Keounyup Chu and Myoungho Sunwoo},
  title   = {Interacting Multiple Model Filter-Based Sensor Fusion of {GPS} With In-Vehicle Sensors for Real-Time Vehicle Positioning},
  journal = {IEEE Transactions on Intelligent Transportation Systems},
  year    = {2012},
  volume  = {13},
  number  = {1},
  pages   = {329--343},
  doi     = {10.1109/TITS.2011.2171033}
}

@article{Javed2026GPSDeniedMapMatching,
  author  = {Nur Uddin Javed and Yuvraj Singh and Qadeer Ahmed},
  title   = {Vehicle Localization in {GPS}-Denied Scenarios Using Arc-Length-Based Map Matching},
  journal = {IEEE Transactions on Intelligent Transportation Systems},
  year    = {2026},
  volume  = {27},
  number  = {4},
  pages   = {4924--4929},
  doi     = {10.1109/TITS.2025.3648744}
}

@article{Qian2026MissingSensorSpoofing,
  author  = {Zhen Qian and Zhigang Wu and Xin Yuan and Fangzhou Fu},
  title   = {{GNSS} Spoofing Detection Under Missing Sensor Data: A Robust Learning Framework},
  journal = {IEEE Transactions on Intelligent Transportation Systems},
  year    = {2026},
  volume  = {27},
  number  = {7},
  pages   = {8129--8141},
  doi     = {10.1109/TITS.2026.3660121}
}

@article{Zhou2024VelocityConsistency,
  author  = {Ziheng Zhou and Hong Li and Zhiyuan Chen and Mingquan Lu},
  title   = {Velocity Consistency Checking Based {GNSS} Spoofing Detection Method for Vehicles},
  journal = {IEEE Transactions on Vehicular Technology},
  year    = {2024},
  volume  = {73},
  number  = {2},
  pages   = {1974--1990},
  doi     = {10.1109/TVT.2023.3321522}
}

@article{Gao2022SlowSpoofing,
  author  = {Yangjun Gao and Guangyun Li},
  title   = {A Slowly Varying Spoofing Algorithm Avoiding Tightly-Coupled {GNSS}/{IMU} With Multiple Anti-Spoofing Techniques},
  journal = {IEEE Transactions on Vehicular Technology},
  year    = {2022},
  volume  = {71},
  number  = {8},
  pages   = {8864--8876},
  doi     = {10.1109/TVT.2022.3174406}
}

@article{Chang2023SpoofingMSF,
  author  = {Jiachong Chang and Feng Huang and Liang Zhang and Dingjie Xu and Li-Ta Hsu},
  title   = {Selection of Areas for Effective {GNSS} Spoofing Attacks to a Vehicle-Mounted {MSF} System Based on Scenario Classification Models},
  journal = {IEEE Transactions on Vehicular Technology},
  year    = {2023},
  volume  = {72},
  number  = {11},
  pages   = {14645--14655},
  doi     = {10.1109/TVT.2023.3279831}
}

@article{Liu2023ResidualFDE,
  author  = {Jiageng Liu and Ge Guo and Renyongkang Zhang},
  title   = {Residual-Based Fault Detection and Exclusion With Enhanced Localization Integrity},
  journal = {IEEE Transactions on Vehicular Technology},
  year    = {2023},
  volume  = {72},
  number  = {5},
  pages   = {5798--5808},
  doi     = {10.1109/TVT.2022.3222416}
}

@article{Chiang2020RefreshedSLAM,
  author  = {Kai-Wei Chiang and Guang-Je Tsai and Hone-Jay Chu and Naser El-Sheimy},
  title   = {Performance Enhancement of {INS}/{GNSS}/Refreshed-{SLAM} Integration for Acceptable Lane-Level Navigation Accuracy},
  journal = {IEEE Transactions on Vehicular Technology},
  year    = {2020},
  volume  = {69},
  number  = {3},
  pages   = {2463--2476},
  doi     = {10.1109/TVT.2020.2966765}
}

@article{Wang2024OSSTransformer,
  author  = {Haowen Wang and Fangzhou Tang and Junyu Wei and Bocheng Zhu and Yuqi Wang and Ke Zhang},
  title   = {Online Semi-Supervised Transformer for Resilient Vehicle {GNSS}/{INS} Navigation},
  journal = {IEEE Transactions on Vehicular Technology},
  year    = {2024},
  volume  = {73},
  number  = {11},
  pages   = {16295--16311},
  doi     = {10.1109/TVT.2024.3422680}
}

@article{Zhou2025DopplerRAIM,
  author  = {Ziheng Zhou and Hong Li and Mingquan Lu},
  title   = {Doppler-Based {RAIM} for {GNSS} Spoofing Detection in Vehicular Applications},
  journal = {IEEE Transactions on Vehicular Technology},
  year    = {2025},
  volume  = {74},
  number  = {7},
  pages   = {10306--10320},
  doi     = {10.1109/TVT.2025.3543612}
}

@article{Chen2025SecurePositionGPS,
  author  = {Qingming Chen and Guoqiang Li and Peng Liu and Zhenpo Wang},
  title   = {Anomaly Detection and Secure Position Estimation Against {GPS} Spoofing Attack: A Security-Critical Study of Localization in Autonomous Driving},
  journal = {IEEE Transactions on Vehicular Technology},
  year    = {2025},
  volume  = {74},
  number  = {1},
  pages   = {87--99},
  doi     = {10.1109/TVT.2024.3454416}
}

@ARTICLE{10959070,
  author={Mohammadi, Ahmad and others},
  journal={IEEE Open Journal of Vehicular Technology}, 
  title={Detection of Multiple Small Biased GPS Spoofing Attacks on Autonomous Vehicles Using Time Series Analysis}, 
  year={2025},
  volume={6},
  number={},
  pages={1152-1163},
  doi={10.1109/OJVT.2025.3559461}}

@INPROCEEDINGS{mohammadi2025gps,
  author={Mohammadi, Ahmad and others},
  booktitle={2025 IEEE International Conference on Systems, Man, and Cybernetics (SMC)}, 
  title={GPS Spoofing Attack Detection in Autonomous Vehicles Using Adaptive DBSCAN}, 
  year={2025},
  volume={},
  number={},
  pages={6247-6252},
  doi={10.1109/SMC58881.2025.11343401}}

@inproceedings{kebria2020autonomous,
  title={Autonomous navigation via deep imitation and transfer learning: a comparative study},
  author={Kebria, Parham M and others},
  booktitle={2020 IEEE international conference on systems, man, and cybernetics (SMC)},
  pages={2907--2912},
  year={2020},
  organization={IEEE}
}

@inproceedings{kebria2018deep,
  title={Deep imitation learning: The impact of depth on policy performance},
  author={Kebria, Parham M and others},
  booktitle={International Conference on Neural Information Processing},
  pages={172--181},
  year={2018},
  organization={Springer}
}

\end{document}